\documentclass[letterpaper]{article} 
\usepackage{aaai2027}  
\usepackage[hyphens]{url}  
\usepackage{graphicx} 
\usepackage{natbib}  
\usepackage{caption} 
\usepackage{algorithm}
\usepackage{algorithmic}

\usepackage{newfloat}
\usepackage{listings}
\DeclareCaptionStyle{ruled}{labelfont=normalfont,labelsep=colon,strut=off} 
\floatstyle{ruled}
\newfloat{listing}{tb}{lst}{}
\floatname{listing}{Listing}

\usepackage{booktabs}

\usepackage{amsfonts}       
\usepackage{nicefrac}       
\usepackage{microtype}      
\usepackage{xcolor}         

\usepackage{subcaption}
\usepackage{makecell} 
\usepackage{multirow}
\usepackage{dsfont}
\usepackage{pifont}
\usepackage{enumitem}
\usepackage{textcomp}
\usepackage{verbatim}
\usepackage{array}
\usepackage{amsmath}
\usepackage{tabularx}
\usepackage{color, colortbl}
\definecolor{LightCyan}{rgb}{0.88,1,1}
\usepackage[titletoc]{appendix}
\usepackage{tcolorbox}
\tcbuselibrary{breakable}

\usepackage{amssymb}
\usepackage{mathtools}
\usepackage{amsthm}
\theoremstyle{plain}
\newtheorem{theorem}{Theorem}

\theoremstyle{definition}
\newtheorem{definition}[theorem]{Definition}

\theoremstyle{remark}

\usepackage[table]{xcolor}

\newcommand{\cmark}{\ding{51}} 
\newcommand{\xmark}{\ding{55}} 

\newcommand{\appsection}[1]{
  \refstepcounter{section}
  \section*{Appendix \Alph{section}: #1}
  \addcontentsline{toc}{section}{Appendix \Alph{section}: #1}
}

\newcommand{\appsubsection}[1]{%
  \refstepcounter{subsection}%
  \subsection*{\Alph{section}.\arabic{subsection}\quad #1}%
  \addcontentsline{toc}{subsection}%
    {\Alph{section}.\arabic{subsection}\quad #1}%
}

\title{Learning Coordination from Drift in LLM-Based Multi-Agent Systems}
\author{
    Sangeun Park\equalcontrib,
    Guhyeon Kang\equalcontrib,
    Minhae Kwon\corresponding
}
\affiliations{
    Department of Electrical and Computer Engineering, Sungkyunkwan University, Republic of Korea\\
    \{sangeun.park, guhyeon.kang, minhae.kwon\corresponding\}@skku.edu
}

\begin{document}

\maketitle

\begin{abstract}
Large language model (LLM)-based multi-agent systems have shown strong collaborative capabilities through communication, planning, and role specialization. However, improving individual decisions does not necessarily ensure stable team behavior over long-horizon interactions. Under partial observability, locally plausible decisions can become mutually incompatible over time, resulting in conflicting sub-goals, redundant work, and progress-free execution loops. We refer to these recurring failures as \emph{coordination drift}. We propose \textbf{DriCo}, which uses coordination drift to learn and revise a shared team-level context. DriCo trains a coordinator to prefer contexts that induce compatible and non-redundant sub-goals. During execution, it selectively updates the context and affected agents' sub-goals when drift emerges. The resulting context guides LLM-based planners and Q-guided actors for hierarchical agent-level execution. We further introduce \textbf{LLM-Overcooked} with diverse layouts and recipes for evaluating long-horizon coordination. Experiments show that DriCo improves performance while reducing unresolved conflicts, redundant sub-goals, and execution loops. These results demonstrate the benefit of learning and revising shared coordination context from observable coordination failures.
\end{abstract}

\begin{links}
    \link{Project Page}{https://9hyeon1225.github.io/DriCo}
    \link{Appendices}{https://arxiv.org/pdf/2612.20517}
\end{links}

\section{Introduction}
\label{sec:1_introduction}
Recent advances in LLMs have enabled multi-agent systems in which multiple agents collaborate through natural language to solve complex tasks~\cite{NEURIPS2024_fa54b0ed, park2026multi2hierarchicalmultiagentdecisionmaking, zhou-etal-2025-efficient}. Natural language provides a flexible interface for exchanging observations, communicating intentions, and coordinating decisions~\cite{estornell2024multillm, leong-etal-2025-amas, kang2026survey, heewonneurips, im2026posthoc}. 
However, better individual reasoning or planning does not ensure compatible decisions across agents over long horizons.

This limitation becomes pronounced under partial observability, where each agent observes only part of the evolving task state. Coordination unfolds through interdependent planning and execution steps, such that an earlier decision can affect the feasibility of subsequent decisions~\cite{sun-etal-2025-collab, wang-etal-2025-agentdropout, 10.5555/3692070.3693936, wang-etal-2025-beyond, zhang2025cut}. As task progress and agent states change, locally reasonable plans may become outdated or inconsistent with the intentions of other agents. These inconsistencies can propagate over time, 
causing agents to pursue incompatible sub-goals, perform redundant work, or repeatedly execute recovery actions without making progress~\cite{li2025llmassisted, liu2024reasoning}. Thus, successful collaboration at one planning step does not guarantee sustained coordination.

We refer to this gradual loss of team-level consistency as \emph{\textbf{coordination drift}}. Coordination drift arises when decisions that are plausible under individual agents' partial observations become inconsistent with the current team state or with one another~\cite{li2025incontext, NEURIPS2024_7d6e85e8, 10610981}. In this work, we characterize coordination drift through three recurring manifestations: conflict between agent sub-goals, unnecessary redundancy in task allocation, and progress-free execution loops. These manifestations provide observable signals for identifying when team-level alignment has degraded~\cite{rath2026agentdriftquantifyingbehavioral, 10.5555/3709347.3743639}.

\begin{figure}[t]
    \vspace{-5pt}
    \centering
    \includegraphics[width=\linewidth, trim=10pt 10pt 10pt 10pt, clip]{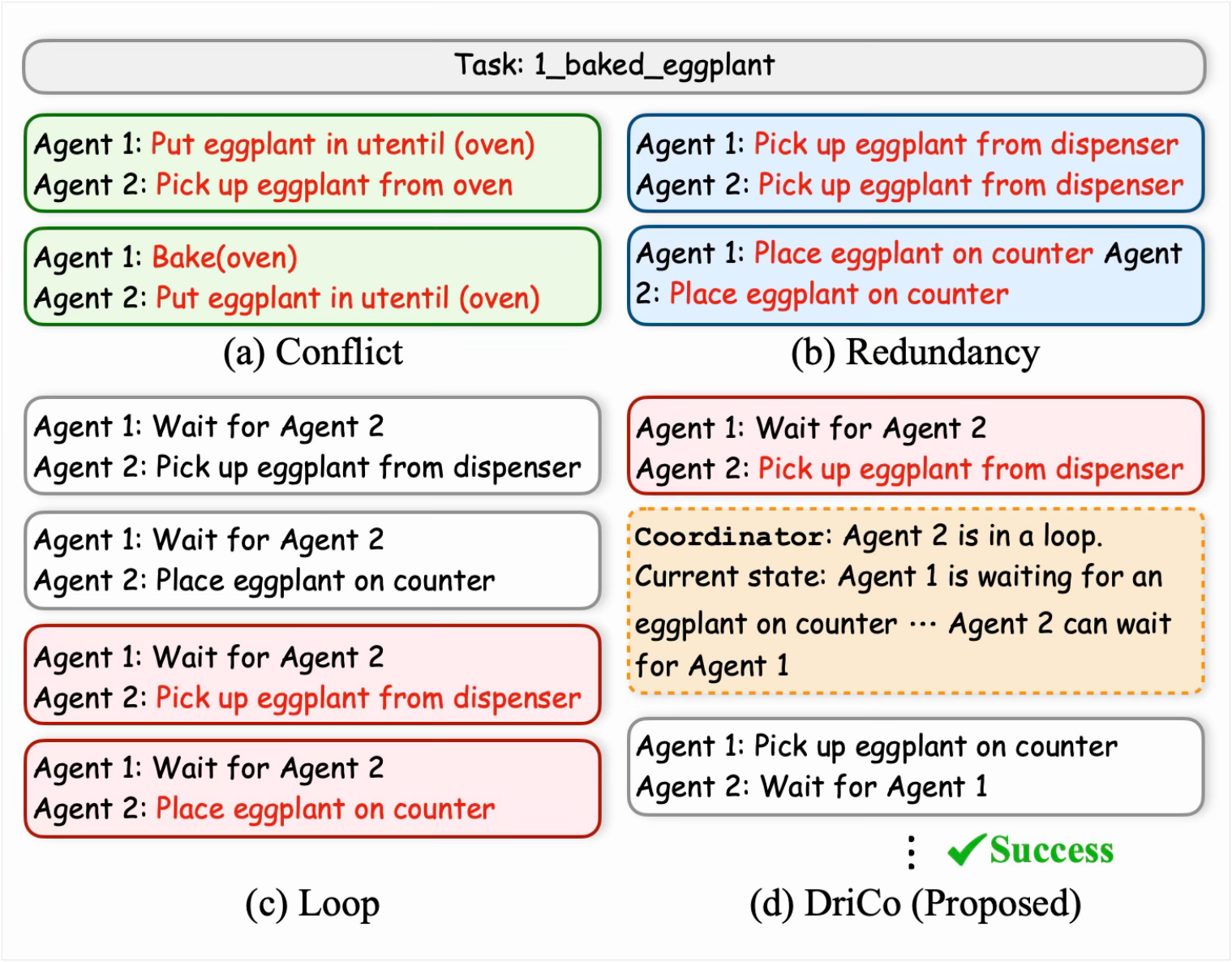}
    \vspace{-13pt}
    \caption{Illustration of coordination drift: (a) Conflict, (b) Redundancy, (c) Loop, and (d) DriCo (Proposed).}
    \label{fig:intro}
    \vspace{-10pt}
\end{figure}

As illustrated in Figure~\ref{fig:intro}, coordination failures can emerge at different stages of interaction. Conflicting or redundant sub-goals often emerge during planning, whereas execution failures may cause agents to repeatedly revisit ineffective behaviors. Existing LLM-based multi-agent systems improve collaboration through repeated communication, predefined workflows, agent routing, and structured orchestration~\cite{ dang2025multiagentcollaborationevolvingorchestration, hong2024metagpt, liu2024integrating}. Although these approaches improve information exchange and organize agent interactions, observable coordination failures are generally treated as outcomes to be corrected rather than as supervision for learning which shared team context should guide future decisions. Moreover, individual agents cannot reliably reconstruct team-level intent and progress from local observations alone. This motivates a mechanism that aggregates distributed information, constructs shared context, and updates that context as coordination conditions evolve~\cite{11324888}.
This raises a key question:
\begin{center}
    \textit{How can observable coordination failures be leveraged to improve long-horizon multi-agent coordination?}
\end{center}

We propose \textbf{DriCo}, a drift-aware coordination framework that uses general coordination drift signals for shared-context learning and execution-time intervention. During training, DriCo compares candidate contexts based on the conflict and unnecessary redundancy of their induced joint sub-goals and trains a Coordinator to prefer lower-drift contexts. During execution, it selectively intervenes when drift emerges. The resulting shared context guides LLM-based Planners in generating agent-specific sub-goals and Q-guided Actors in executing them, connecting team-level coordination with value-aware hierarchical execution.
We further introduce \textbf{LLM-Overcooked}, an LLM-oriented extension of Overcooked-AI~\cite{carroll2019utility} with diverse layouts, structured recipes, disjoint training and evaluation recipe sets, and reference trajectories for learning coordination policies. Compared with prior Overcooked-style benchmarks~\cite{sun-etal-2025-collab}, LLM-Overcooked supports systematic evaluation of in-layout
coordination generalization to held-out recipe compositions. Experiments show that DriCo improves performance while reducing unresolved conflicts, redundant sub-goals, and execution loops.

In summary, our contributions are as follows:
(1) We characterize long-horizon coordination drift through three general failure conditions---conflict, unnecessary redundancy, and progress-free loops---providing an operational representation of team-level failures under partial observability.
(2) We propose DriCo, which learns shared contexts from drift-derived preferences and selectively revises the context and affected agents' sub-goals. Context-aware Planner and Q-guided Actor further connect team-level coordination with reliable hierarchical execution.
(3) We introduce LLM-Overcooked for evaluating coordination across diverse layouts with disjoint training and evaluation recipe sets.

\section{Related Work}\label{sec:2_related_work}
LLM-based multi-agent systems enable collaboration through natural-language interaction.
Prior work can be grouped by its optimization target.
Communication- and orchestration-centric approaches improve information flow and efficiency through debate, centralized coordination, and predefined workflows.
Planning-centric approaches improve plan quality and feasibility through deliberation, task decomposition, and revision~\cite{yao2025spinbench}.
Both address compatibility among successive agent sub-goals indirectly.
Learning-based approaches optimize task returns, value estimates, or preferences~\cite{NEURIPS2024_1588dc2b, kangcikm, kangneurips}.
These objectives may fail to distinguish conflicts, unnecessary redundancy, and progress-free loops.
DriCo uses drift-derived preferences to learn which shared context should guide subsequent agent decisions.
For further discussion, see Appendix A of our extended version~\cite{park2026drico}.

\section{Problem Formulation}
\label{sec:3_problem_setups}
\subsection{Cooperative Sequential Decision-Making}
We consider a cooperative multi-agent setting with $N$ environment-interacting agents that share a common task objective. Environment actions are selected by agent-level policies under partial observability, while an additional non-acting \texttt{Coordinator} aggregates agent-level information and broadcasts shared context.
We formalize this sequential decision-making problem as a decentralized partially observable Markov decision process, defined as
$M = \langle \mathcal{I}, \mathcal{S}, \{\mathcal{O}_i\}_{i \in \mathcal{I}}, \{\mathcal{A}_i\}_{i \in \mathcal{I}}, \mathcal{T}, \{\Omega_i\}_{i \in \mathcal{I}}, \mathcal{R}, \gamma \rangle$, where $\mathcal{I} = \{1,\dots,N\}$ denotes the set of agents, $\mathbf{s}_t \in \mathcal{S}$ denotes the global state at timestep $t$, $o_{t,i} \in \mathcal{O}_i$ denotes the observation of agent $i$, and $a_{t,i} \in \mathcal{A}_i$ denotes its action. 
Each agent has its own action space $\mathcal{A}_i$, which is not necessarily shared across agents.
The joint observation and joint action are denoted by $\mathbf{o}_t = (o_{t,1}, \dots, o_{t,N})$ and $\mathbf{a}_t = (a_{t,1}, \dots, a_{t,N})$, respectively, with the joint action space defined as $\mathcal{A} = \mathcal{A}_1 \times \cdots \times \mathcal{A}_N$. 
The state transition function is given by $\mathcal{T} : \mathcal{S}\times\mathcal{A}\rightarrow\Delta(\mathcal{S})$, the observation function for agent $i$ is given by $\Omega_i : \mathcal{S}\rightarrow \Delta(\mathcal{O}_i)$, $\mathcal{R} : \mathcal{S}\times\mathcal{A}\times\mathcal{S}\rightarrow \mathbb{R}$ denotes the reward, and $\gamma \in [0,1)$ is the discount factor. Notation details are provided in Appendix~\ref{appendix:notation} of our extended version~\cite{park2026drico}.

\begin{figure*}[t]
    \includegraphics[width=0.9\linewidth, trim=5pt 5pt 5pt 7pt, clip]{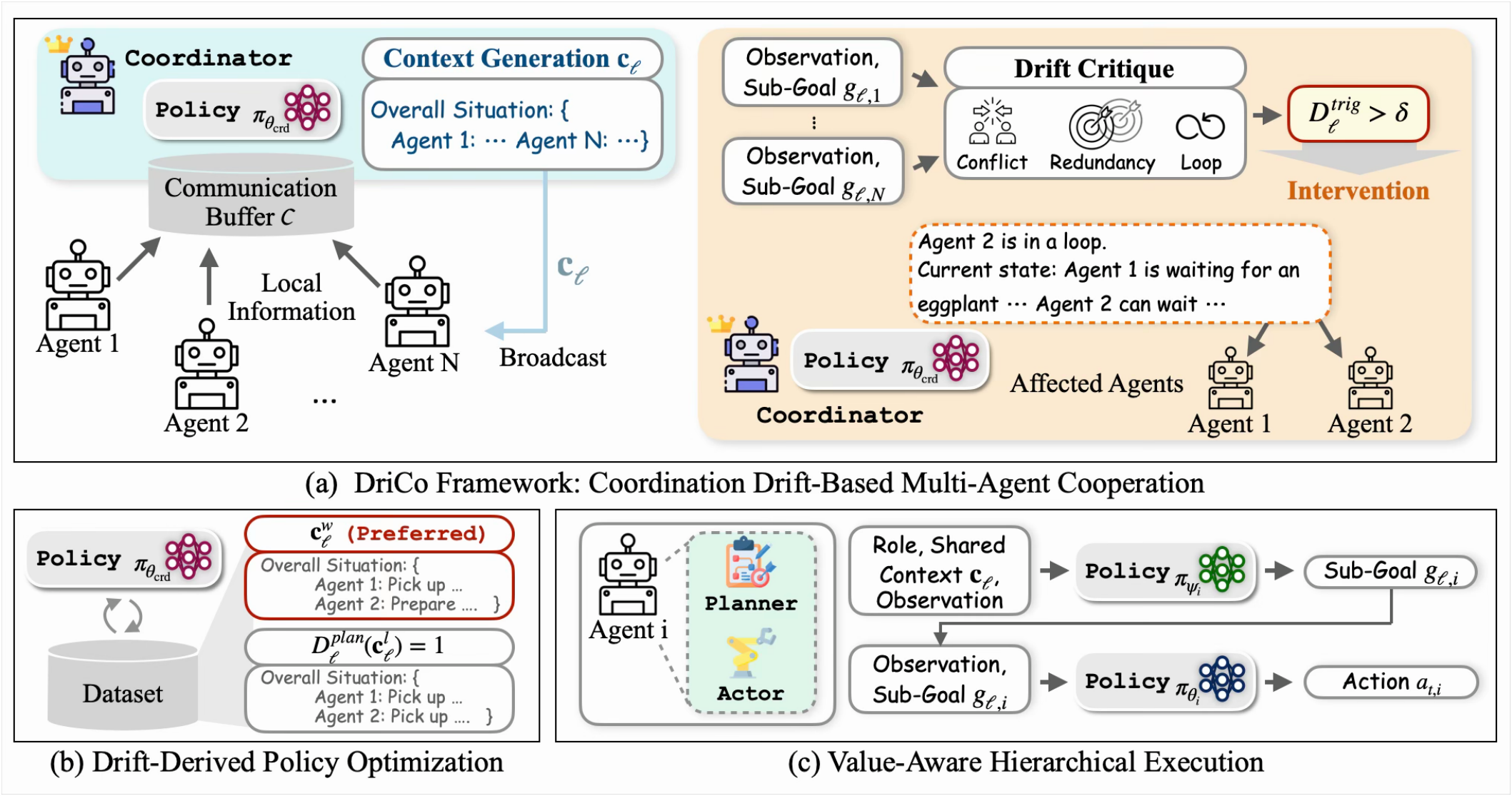}
    \centering
    \caption{Overview of DriCo. \textbf{(a) DriCo Framework: Coordination Drift-Based Multi-Agent Cooperation.} \texttt{Coordinator} constructs a shared context, evaluates coordination drift, and selectively revises the context and affected agents' sub-goals. \textbf{(b) Drift-Derived Policy Optimization.} Candidate contexts are ranked by the planning drift of their induced joint sub-goals. \textbf{(c) Value-Aware Hierarchical Execution.} \texttt{Planner} generates coordinated sub-goals and \texttt{Actor} executes low-level actions.}
    \label{fig:framework}
    \vspace{-10pt}
\end{figure*}

\subsection{Model Structures}
We consider shared context as the interface between team-level coordination and agent-level decision-making. \texttt{Coordinator} constructs this context from distributed agent information, while hierarchical \texttt{Planner} and \texttt{Actor} modules translate it into agent-specific sub-goals and environment actions.

\paragraph{Team-Level Coordination.}
We introduce \texttt{Coordinator} $\pi_{\theta_{\mathrm{crd}}}$ that supports team-level coordination without directly executing actions in the environment.
At each planning step $\ell$, agents send their local observations and sub-goals to a communication buffer $\mathcal{C}$, from which \texttt{Coordinator} constructs a shared context $\mathbf c_\ell$ summarizing the team state and role-specific responsibilities. The shared context $\mathbf c_\ell$ and the fixed agent role $\rho_i$ are then provided to agent $i$'s \texttt{Planner}.
We model coordination as a sequential decision-making process over planning steps. 

\paragraph{Hierarchical Decision-Making.}
Each agent follows a hierarchical policy consisting of a high-level \texttt{Planner} $\pi_{\psi_i}$ and a low-level \texttt{Actor} $\pi_{\theta_i}$.
At planning step $\ell$, \texttt{Planner} generates an agent-specific sub-goal
$g_{\ell,i} \sim \pi_{\psi_i}(\cdot \mid \rho_{i}, o_{\tau_\ell,i}, \mathbf{c}_\ell)$.
During the execution segment following planning step $\ell$, \texttt{Actor} executes actions
$a_{t,i} \sim \pi_{\theta_i}(\cdot \mid o_{t,i}, g_{\ell,i})$. \texttt{Actor} is trained with an agent-specific reward $r_{t,i}^{\mathrm{agent}}$ to optimize sub-goal execution $\max_{\theta_i}\mathcal{J}^{\mathrm{act}}_i = \mathbb{E}\!\left[ \sum_t \gamma^t r_{t,i}^{\mathrm{agent}} \right]$.

\subsection{Coordination Drift as an Operational Signal}
\label{sec:3.3_coordination_drift}
We introduce coordination drift as an operational signal for detecting team-level failures and comparing the shared contexts that induce agent sub-goals. Such failures commonly appear as conflict, redundancy, and loops.

\begin{definition}[Coordination Drift]
\label{definition_4.1}
Coordination drift represents observable deviations from mutually compatible sub-goals and progress-making execution during a sequential interaction. 
Let $\pi_{\theta_{\mathrm{crd}}}$ denote \texttt{Coordinator} policy, and let
$\{\pi_{\psi_i}\}_{i=1}^N$ and $\{\pi_{\theta_i}\}_{i=1}^N$ denote the agent-level
\texttt{Planner} and \texttt{Actor} policies, respectively.
At planning step $\ell$, let $\tau_\ell$ denote the environment timestep at which the $\ell$-th planning decision is made.
Coordination drift is computed from the candidate sub-goals
$\mathbf{g}_{\ell}=(g_{\ell,1},\ldots,g_{\ell,N})$, the shared context $\mathbf{c}_{\ell}$, and the previously executed action history up to $\tau_\ell$.

We define the coordination drift vector as $\mathbf{d}_{\ell}=(d_{\ell}^{\mathrm{conf}},d_{\ell}^{\mathrm{red}},d_{\ell}^{\mathrm{loop}})$ with its components given as follows.
\begin{align}
    d_{\ell}^{\mathrm{conf}}
    &=
    \sum_{i<j}
    \phi_g(g_{\ell,i}, g_{\ell,j}, \mathbf{c}_{\ell}), 
    \notag
\end{align}
\begin{align}
    d_{\ell}^{\mathrm{red}}
    &=
    \sum_{i<j}
    \mathds{1}\!\left[\kappa(g_{\ell,i})=\kappa(g_{\ell,j})\right]\phi_{r}(g_{\ell,i},g_{\ell,j},\mathbf{c}_{\ell}), \notag \\
    d_{\ell}^{\mathrm{loop}}
    &=
    \sum_{i=1}^{N}
    \mathds{1}\!\left[
    \mathrm{Loop}(a_{\tau_\ell-k:\tau_\ell-1,i})
    \right].
    \notag
\end{align}

The scalar trigger drift used to invoke intervention is
$ D_{\ell}^{\mathrm{trig}}
    =
    \lambda_c d_{\ell}^{\mathrm{conf}}
    +
    \lambda_r d_{\ell}^{\mathrm{red}}
    +
    \lambda_l d_{\ell}^{\mathrm{loop}}$, where
    $\lambda_c,\lambda_r,\lambda_l \ge 0 $.
For within-step revision, we define the planning drift as
$D_{\ell}^{\mathrm{plan}}
    =
    \lambda_c d_{\ell}^{\mathrm{conf}}
    +
    \lambda_r d_{\ell}^{\mathrm{red}}$.
\end{definition}
Here, $d_{\ell}^{\mathrm{conf}}$, $d_{\ell}^{\mathrm{red}}$, and $d_{\ell}^{\mathrm{loop}}$ measure incompatible sub-goals, unnecessary duplicate work, and progress-free execution loops, respectively. 
The function $\phi_g$ detects incompatible sub-goal pairs, while $\kappa(\cdot)$ maps sub-goals to canonical task intents and $\phi_r$ excludes duplicates required for joint execution or distinct task instances.
$D_{\ell}^{\mathrm{trig}}$ triggers intervention, whereas $D_{\ell}^{\mathrm{plan}}$ evaluates within-step revisions. 
These drift functions can be instantiated from domain-relevant constraints and progress signals. Further details are provided in Appendix~\ref{appendix:theoretical_analysis} of our extended version~\cite{park2026drico}.

\section{DriCo: Learning Drift-Aware Coordination}
\label{sec:4_proposed_solutions}
DriCo uses coordination drift in two complementary ways: as preference supervision for learning shared contexts and as a trigger for selective intervention during execution. 
As illustrated in Figure~\ref{fig:framework}(a), agents send local information to a communication buffer, from which \texttt{Coordinator} constructs a shared context containing team progress and agent-specific responsibilities. Conditioned on the shared context, role, and local observation, each \texttt{Planner} generates an agent-specific sub-goal, which \texttt{Actor} executes through low-level actions. Upon sub-goal termination, DriCo updates the shared context using the latest agent information and proceeds to the next planning step.

\begin{algorithm}[t]
\caption{\textbf{DriCo}: Drift-Aware Intervention}
\label{alg:drico_coordination_loop}
\begin{algorithmic}[1]
\STATE {\bfseries Require:}
$\mathcal{C}, \pi_{\theta_{\mathrm{crd}}},
\{\pi_{\psi_i}\}_{i=1}^{N}, \{\rho_i\}_{i=1}^{N},
T_{\mathrm{plan}},
\delta, \delta_{\mathrm{plan}}, K$

\FOR{$\tau_\ell \in T_{\mathrm{plan}}$}
    \STATE Collect $\{o_{\tau_\ell,i}\}_{i=1}^{N}$
    and update $\mathcal{C}$

    \STATE Form
    $\mathbf{x}_{\ell}\leftarrow
    (\{o_{\tau_\ell,i}\}_{i=1}^{N},
    \{g_{\ell-1,i}\}_{i=1}^{N})$

    \STATE Sample
    $\mathbf{c}_{\ell}\sim
    \pi_{\theta_{\mathrm{crd}}}
    (\cdot\mid\mathbf{x}_{\ell})$
    and
    $g_{\ell,i}\sim
    \pi_{\psi_i}
    (\cdot\mid
    o_{\tau_\ell,i},\mathbf{c}_{\ell},\rho_i)$
    for all $i$

    \STATE Compute
    $(D_{\ell}^{\mathrm{trig}},
    D_{\ell}^{\mathrm{plan}},
    \mathcal{M}_{\ell},
    \mathcal{I}_{\ell}^{\mathrm{aff}})$;
    set $j\leftarrow0$

    \IF{$D_{\ell}^{\mathrm{trig}}>\delta$}
        \WHILE{$
        j<K
        \land
        \left(
        j=0
        \lor
        D_{\ell}^{\mathrm{plan}} > \delta_{\mathrm{plan}}
        \right)
        $}
            \STATE Regenerate $\mathbf{c}_{\ell}$ and
            $\{g_{\ell,i}\}_{i\in
            \mathcal{I}_{\ell}^{\mathrm{aff}}}$

            \STATE Recompute
                $(D_{\ell}^{\mathrm{plan}},
                \mathcal{M}_{\ell},
                \mathcal{I}_{\ell}^{\mathrm{aff}})$
            \STATE $j \leftarrow j+1$
        \ENDWHILE
    \ENDIF

    \STATE Execute the resulting sub-goals $\{g_{\ell,i}\}_{i=1}^{N}$
\ENDFOR
\end{algorithmic}
\end{algorithm}
\subsection{Drift-Aware Shared-Context Learning and Intervention}
\label{sec:4.1_coordinator_coordination}
\paragraph{Shared Context Construction.}
At planning step $\ell$, each agent sends its local information, including the current local observation and the previous sub-goal, to the communication buffer $\mathcal{C}$. \texttt{Coordinator} aggregates this information, $\mathbf{x}_\ell=(\{o_{\tau_\ell,i}\}_{i=1}^{N},\{g_{\ell-1,i}\}_{i=1}^{N})$, and transforms it into a structured shared context $\mathbf{c}_\ell \sim \pi_{\theta_{\mathrm{crd}}}(\cdot \mid \mathbf{x}_\ell)$.
This context summarizes team-level task progress, each agent's current state, the team's intended direction, and role-specific responsibilities. The shared context is then provided to each agent's \texttt{Planner} to guide the generation of candidate sub-goals.

\paragraph{Drift-Derived Policy Optimization.}
We train \texttt{Coordinator} to select shared contexts that induce compatible and non-redundant joint sub-goals (Figure~\ref{fig:framework}(b)). A coordination state does not generally admit a unique ground-truth shared context. Multiple contexts may be plausible, but they can induce joint sub-goals with different levels of compatibility. We therefore learn \texttt{Coordinator} comparatively by preferring contexts that induce lower coordination drift.
Given a set of candidate contexts, we define the coordination score 
$s(\mathbf{c}_\ell) = - D_{\ell}^{\mathrm{plan}}(\mathbf{c}_\ell)$, where $D_{\ell}^{\mathrm{plan}}(\mathbf{c}_\ell)$ is defined in Definition~\ref{definition_4.1}, evaluated using the sub-goals generated under the candidate context $\mathbf{c}_\ell$.
The loop component remains identical across candidate contexts at the same planning step because it is computed from previously executed actions.
We construct a pairwise preference $(\mathbf{c}_\ell^{w}, \mathbf{c}_\ell^{l})$ whenever $s(\mathbf{c}_\ell^{w}) > s(\mathbf{c}_\ell^{l})$,
such that the context inducing lower coordination drift is preferred.
We then optimize \texttt{Coordinator} as follows.
\begin{align}
\mathcal{L}_{\mathrm{crd}}(\theta_{\mathrm{crd}})
= 
-\mathbb{E}
\Big[
\log \sigma & \Big(
\beta \log
\frac{
\pi_{\theta_{\mathrm{crd}}}(\mathbf{c}_\ell^{w}\mid \mathbf x_\ell)
}{
\pi_{\theta_\mathrm{crd}}^{\mathrm{ref}}(\mathbf{c}_\ell^{w}\mid \mathbf x_\ell)
} \notag \\
& -
\beta \log
\frac{
\pi_{\theta_{\mathrm{crd}}}(\mathbf{c}_\ell^{l}\mid \mathbf x_\ell)
}{
\pi_{\theta_\mathrm{crd}}^{\mathrm{ref}}(\mathbf{c}_\ell^{l}\mid \mathbf x_\ell)
}
\Big)
\Big]
\label{eq:coordinator_train}
\end{align}
In \eqref{eq:coordinator_train}, $\pi_{\theta_\mathrm{crd}}^{\mathrm{ref}}$ denotes the reference \texttt{Coordinator} policy, $\beta$ controls the strength of preference optimization, and $\mathcal{D}_{\mathrm{crd}}$ is the coordinator preference dataset.
Accordingly, the objective encourages \texttt{Coordinator} to generate shared contexts that lead the agents to produce mutually compatible and non-redundant sub-goals.

\paragraph{Intervention.} 
During execution, given candidate sub-goals from \texttt{Planner}, \texttt{Coordinator} evaluates the trigger drift $D_{\ell}^{\mathrm{trig}}$ defined in Definition~\ref{definition_4.1}. If $D_\ell^{\mathrm{trig}} \le \delta$, where $\delta$ denotes the intervention threshold, the candidates $\{g_{\ell,i}\}_{i=1}^{N}$ are accepted. Otherwise, \texttt{Coordinator} identifies the affected agents $\mathcal{I}_\ell^{\mathrm{aff}}$ associated with the active drift components. At each revision iteration, \texttt{Coordinator} autoregressively regenerates
the shared context $\mathbf{c}_\ell$ and asks only agents in $\mathcal{I}_\ell^{\mathrm{aff}}$ to regenerate their sub-goals. 
The revision loop repeats this process until $D_\ell^{\mathrm{plan}}\leq\delta_{\mathrm{plan}}$ or the maximum number of revisions $K$ is reached. If loop drift is active, it enforces one recovery revision because the loop indicator cannot be re-evaluated as resolved within the current planning step. Additional revisions are performed only when the regenerated sub-goals still exceed the planning-drift threshold (Algorithm~\ref{alg:drico_coordination_loop}). 

\subsection{Hierarchical Agent Planning and Execution}
\label{sec:4.2_hierarchical_architecture}
\paragraph{\texttt{Planner}: Context-Aware Planning.}
Let $\tau_\ell$ denote the environment timestep at which the $\ell$-th planning decision is made.
At planning step $\ell$, given the assigned role $\rho_{i}$, shared context $\mathbf{c}_\ell$, and local observation $o_{\tau_\ell,i}$, \texttt{Planner} generates an agent-specific sub-goal
$g_{\ell,i} \sim \pi_{\psi_i}(\cdot \mid \rho_{i}, \mathbf{c}_\ell, o_{\tau_\ell,i})$.
As illustrated in Figure~\ref{fig:framework}(c), \texttt{Planner} leverages $\mathbf{c}_\ell$ to produce sub-goals that are consistent with team-level coordination, while respecting the assigned role and local task constraints.
The generated sub-goals are provided to \texttt{Coordinator}, which performs drift-aware validation and may request revision when coordination quality degrades.

\texttt{Planner} is trained via supervised fine-tuning on agent-specific sub-goals, providing a stable prior for context-aware planning.
Given an offline dataset $\mathcal{D}_{\mathrm{plan}}$, where each example consists of $(\rho_{i}, \mathbf{c}_\ell, o_{\tau_\ell,i}, g_{\ell,i})$, we optimize the following negative log-likelihood objective.
\begin{align}
\mathcal{L}_{\mathrm{plan}}(\psi_i)
= -\mathbb{E}
\left[
\log \pi_{\psi_i}\!\left(g_{\ell,i} \mid \rho_{i}, \mathbf{c}_\ell, o_{\tau_\ell,i}\right)
\right]
\label{eq:planner}
\end{align}
In \eqref{eq:planner}, this objective trains \texttt{Planner} to imitate coordinated reference sub-goals in $\mathcal{D}_{\mathrm{plan}}$.

\begin{theorem}[Non-Increase of Sub-Goal Perplexity via Shared Context]
Let $g^{\star}_{\ell,-i}$ denote the reference sub-goals of agents other than agent $i$. 
Then conditioning on the shared context $\mathbf{c}_\ell$ cannot increase the perplexity (PPL) of $g^{\star}_{\ell,-i}$, i.e., 
\begin{align}
    \mathrm{PPL}(g^{\star}_{\ell,-i} \mid o_{\tau_\ell,i}, \mathbf{c}_\ell)
    \le
    \mathrm{PPL}(g^{\star}_{\ell,-i} \mid o_{\tau_\ell,i}).
    \notag
\end{align}
Herein, the conditional perplexity is defined as 
$\mathrm{PPL}(g^{\star}_{\ell,-i}\mid y)=\exp\left(H(g^{\star}_{\ell,-i}\mid y)\right)$.
\end{theorem}
This result establishes a non-increase in conditional entropy under the underlying joint distribution when shared context is included as an additional conditioning variable. When $c_\ell$ contains coordination-relevant information, it can reduce uncertainty about teammates' intended sub-goals and help \texttt{Planner} generate more team-compatible sub-goals.

\begin{proof}
    See Appendix~\ref{appendix:theoretical_analysis} of our extended version~\cite{park2026drico}.
\end{proof}

\paragraph{\texttt{Actor}: Q-Guided Preference Optimization.}
Given the local observation $o_{t,i}$ and the accepted sub-goal $g_{\ell,i}$, \texttt{Actor} executes actions according to $a_{t,i} \sim \pi_{\theta_i}(\cdot \mid o_{t,i}, g_{\ell,i})$, adapting to fine-grained environmental dynamics (Figure~\ref{fig:framework}(c)).
Here, $a_{t,i}$ includes an environment action and a
\texttt{<done>} signal indicating whether the current sub-goal has been completed or has become infeasible.
When the \texttt{<done>} signal is active, or when the maximum horizon is reached, execution of the current sub-goal terminates.

To train \texttt{Actor}, we introduce a sub-goal-conditioned Q-guided preference optimization objective. Let $\zeta_{t,i}=(o_{t,i},g_{\ell,i})$ denote the actor input, and let $Q_{\omega_i}(\zeta_{t,i},a_{t,i})$ denote the corresponding action-value function, which estimates the long-term return of executing action $a_{t,i}$ under the current observation and assigned sub-goal.
For training, multiple candidate actions are sampled from \texttt{Actor} for the same $\zeta_{t,i}$ and scored by $Q_{\omega_i}$. 
The highest-valued candidate is treated as the preferred action $a_{t,i}^{w}$, while a lower-valued candidate is used as the less-preferred action $a_{t,i}^{l}$.
These pairs are collected to construct $\mathcal{D}_{\mathrm{act}}^{\mathrm{pref}}$.
\texttt{Actor} is then optimized on this preference dataset using the following objective.
\begin{align}
\mathcal{L}_{\mathrm{act}}(\theta_i)
= -\mathbb{E}
\Big[
\log \sigma & \Big(
\beta \log
\frac{\pi_{\theta_i}(a^w_{t,i} \mid \zeta_{t,i})}{\pi^{\mathrm{ref}}_{\theta_i}(a^w_{t,i} \mid \zeta_{t,i})} \notag \\
&-
\beta \log
\frac{\pi_{\theta_i}(a^l_{t,i} \mid \zeta_{t,i})}{\pi^{\mathrm{ref}}_{\theta_i}(a^l_{t,i} \mid \zeta_{t,i})}
\Big)
\Big]
\label{eq:actor}
\end{align}
In~\eqref{eq:actor}, this objective encourages \texttt{Actor} to favor actions with higher sub-goal-conditioned value estimates, thereby improving the consistency between high-level planning and low-level execution.
Details are provided in Appendix~\ref{appendix:training} of our extended version~\cite{park2026drico}.


\subsection{Communication Cost Analysis}
\label{sec:communication_cost}
DriCo replaces dense pairwise discussion with sparse coordinator-mediated updates. Let $K_{\mathrm{disc}}$, $K_{\mathrm{up}}$, and $K_{\mathrm{coor}}$ denote the maximum pairwise, agent-to-coordinator, and coordinator-to-agent message sizes, respectively. Over horizon $T$, dense discussion costs $C_{\mathrm{disc}}=\mathcal{O}(TN^2K_{\mathrm{disc}})$, while DriCo costs $C_{\mathrm{coor}}=\mathcal{O}\!\left(HN(K_{\mathrm{up}}+K_{\mathrm{coor}})\right)$ for coordinator invocations $H$. This comparison shows that DriCo replaces repeated quadratic pairwise exchange with coordinator-mediated communication that is linear in the number of agent-message transmissions per invocation and occurs only at coordinator invocation steps rather than at every primitive timestep. Its communication advantage depends on the invocation ratio $H/T$ and relative message sizes, increasing as updates become less frequent. See Appendix~\ref{appendix:communication} of our extended version~\cite{park2026drico}.

\section{Experiments}
\label{sec:5_experiments}
\begin{figure}[t]
    \centering
    \vspace{-5pt}
    \includegraphics[width=0.9\linewidth, trim=10pt 10pt 10pt 10pt, clip]{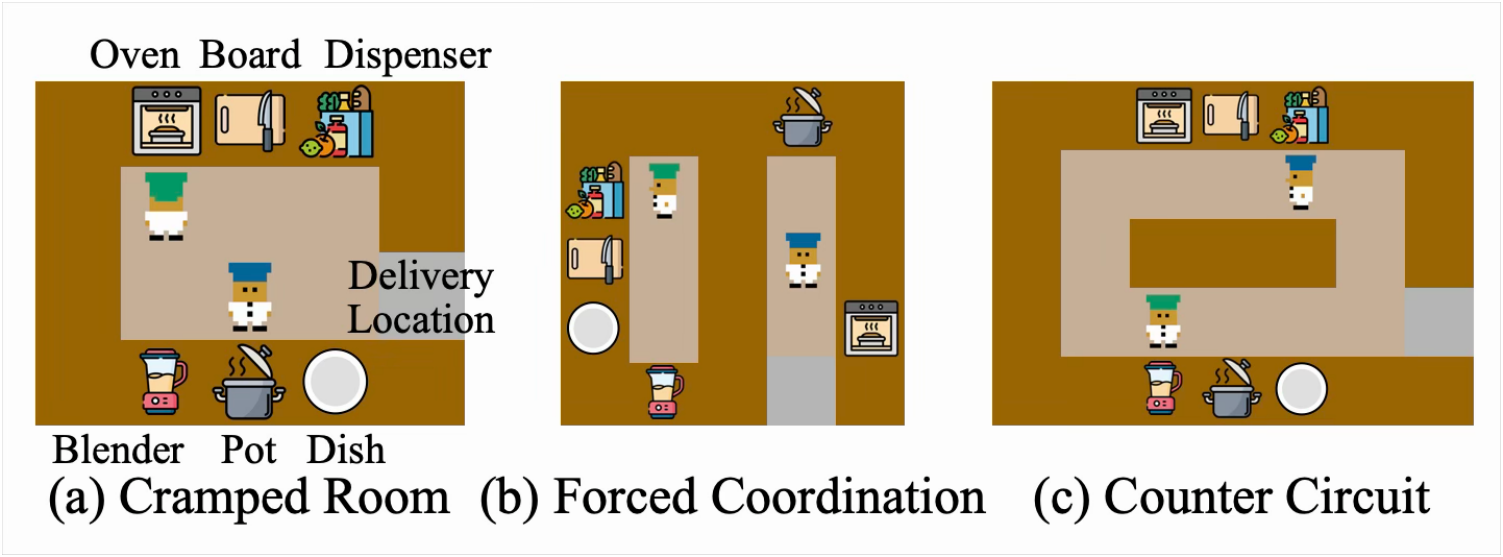}
    \vspace{-5pt}
    \caption{Example layouts in LLM-Overcooked.}
    \label{fig:benchmark}
    \vspace{-12pt}
\end{figure}

\begin{table*}[t]
\centering
\small
\begin{tabular}{lll|cccccc|c}
\toprule
\textbf{Benchmarks} & \textbf{Backbones} & \textbf{Methods}
& \multicolumn{7}{c}{\textbf{Success Rate (SR) [\%] | Progress Completeness (PC) [\%]}} \\
\cmidrule(lr){4-10}
& & & \textbf{L1} & \textbf{L2} & \textbf{L3} & \textbf{L4} & \textbf{L5} & \textbf{L6} & \textbf{Avg.} \\
\midrule

\multirow{10}{*}{\rotatebox[origin=c]{90}{LLM-Overcooked}}
& \multirow{5}{*}{Qwen-2.5 7B}
& RoCo
& $20\,|\,43$ & $0\,|\,62$ & $0\,|\,37$ & $0\,|\,31$ & $0\,|\,26$ & $0\,|\,14$ & $3\,|\,36$ \\
& & ProAgent
& $17\,|\,77$ & $17\,|\,45$ & $0\,|\,29$ & $0\,|\,25$ & $0\,|\,17$ & $0\,|\,23$ & $6\,|\,36$ \\
& & Collab-Overcooked
& $60\,|\,87$ & $0\,|\,31$ & $0\,|\,19$ & $0\,|\,32$ & $0\,|\,28$ & $0\,|\,18$ & $10\,|\,36$ \\
& & CoELA
& $40\,|\,95$ & $0\,|\,47$ & $0\,|\,23$ & $0\,|\,28$ & $0\,|\,13$ & $0\,|\,13$ & $7\,|\,37$ \\
\cmidrule(lr){3-10}
& & \textbf{DriCo (Proposed)}
& \cellcolor{LightCyan}$\mathbf{80\,|\,91}$
& \cellcolor{LightCyan}$\mathbf{93\,|\,95}$
& \cellcolor{LightCyan}$\mathbf{40\,|\,61}$
& \cellcolor{LightCyan}$\mathbf{46\,|\,62}$
& \cellcolor{LightCyan}$\mathbf{7\,|\,36}$
& \cellcolor{LightCyan}$\mathbf{0\,|\,24}$
& \cellcolor{LightCyan}$\mathbf{44\,|\,62}$ \\
\cmidrule(lr){2-10}

& \multirow{5}{*}{Llama-3.1 8B}
& RoCo
& $20\,|\,80$ & $0\,|\,47$ & $0\,|\,50$ & $0\,|\,47$ & \cellcolor{LightCyan}$0\,|\,36$ & $0\,|\,24$ & $3\,|\,47$ \\
& & ProAgent
& $17\,|\,81$ & $0\,|\,51$ & $0\,|\,50$ & $0\,|\,47$ & $0\,|\,23$ & $0\,|\,21$ & $3\,|\,46$ \\
& & Collab-Overcooked
& $0\,|\,91$ & $0\,|\,25$ & $0\,|\,36$ & $0\,|\,34$ & $0\,|\,11$ & $0\,|\,20$ & $0\,|\,36$ \\
& & CoELA
& $0\,|\,75$ & \cellcolor{LightCyan}$20\,|\,71$ & $0\,|\,45$ & $0\,|\,36$ & $0\,|\,35$ & $0\,|\,19$ & $3\,|\,47$ \\
\cmidrule(lr){3-10}
& & \textbf{DriCo (Proposed)}
& \cellcolor{LightCyan}$\mathbf{73\,|\,82}$
& $10\,|\,43$
& \cellcolor{LightCyan}$\mathbf{50\,|\,62}$
& \cellcolor{LightCyan}$\mathbf{70\,|\,77}$
& $0\,|\,24$
& \cellcolor{LightCyan}$\mathbf{0\,|\,33}$
& \cellcolor{LightCyan}$\mathbf{34\,|\,54}$ \\

\midrule

\textbf{Benchmarks} & \textbf{Backbones} & \textbf{Methods} & \multicolumn{7}{c}{\textbf{Success Rate (SR) [\%]}} \\
\cmidrule(lr){4-10}
& & & \textbf{Sweep} & \textbf{Sort} & \textbf{Cabinet} & \textbf{Sandwich} & \textbf{Rope} & \textbf{Pack} & \textbf{Avg.} \\
\midrule
\multirow{10}{*}{\rotatebox[origin=c]{90}{RoCoBench}}
& \multirow{5}{*}{Qwen-2.5 7B}
& RoCo
& $0$ & $0$ & $0$ & $0$ & $0$ & $0$ & $0$ \\
& & ProAgent
& $0$ & $0$ & $0$ & $0$ & $0$ & $0$ & $0$ \\
& & Collab-Overcooked
& $0$ & $0$ & $17$ & $0$ & $0$ & $0$ & $3$ \\
& & CoELA
& \cellcolor{LightCyan}$97$ & $70$ & \cellcolor{LightCyan}$33$ & $23$ & $70$ & $0$ & $49$ \\
\cmidrule(lr){3-10}
& & \textbf{DriCo (Proposed)}
& \cellcolor{LightCyan}$\mathbf{97}$
& \cellcolor{LightCyan}$\mathbf{83}$
& \cellcolor{LightCyan}$\mathbf{33}$
& \cellcolor{LightCyan}$\mathbf{70}$
& \cellcolor{LightCyan}$\mathbf{80}$
& $0$
& \cellcolor{LightCyan}$\mathbf{61}$ \\
\cmidrule(lr){2-10}
& \multirow{5}{*}{Llama-3.1 8B}
& RoCo
& $0$ & $0$ & $0$ & $0$ & $0$ & $0$ & $0$ \\
& & ProAgent
& $0$ & $0$ & $0$ & $0$ & $0$ & $0$ & $0$ \\
& & Collab-Overcooked
& $0$ & $0$ & $0$ & $0$ & $0$ & $0$ & $0$ \\
& & CoELA
& $93$ & $57$ & \cellcolor{LightCyan}$33$ & $33$ & \cellcolor{LightCyan}$53$ & $0$ & $45$ \\
\cmidrule(lr){3-10}
& & \textbf{DriCo (Proposed)}
& \cellcolor{LightCyan}$\mathbf{97}$
& \cellcolor{LightCyan}$\mathbf{63}$
& \cellcolor{LightCyan}$\mathbf{33}$
& \cellcolor{LightCyan}$\mathbf{97}$
& $47$
& \cellcolor{LightCyan}$\mathbf{3}$
& \cellcolor{LightCyan}$\mathbf{57}$ \\
\bottomrule
\end{tabular}
\caption{Performance across benchmarks.
For LLM-Overcooked Cramped Room, each entry reports Success Rate (SR) and Progress Completeness (PC), both in percent, formatted as SR [\%] | PC [\%]; for RoCoBench, each entry reports only SR [\%].}
\label{tab:overcooked_full}
\end{table*}

\begin{figure*}[!t]
    \centering
    \includegraphics[width=\linewidth, trim=10pt 10pt 10pt 4pt, clip]{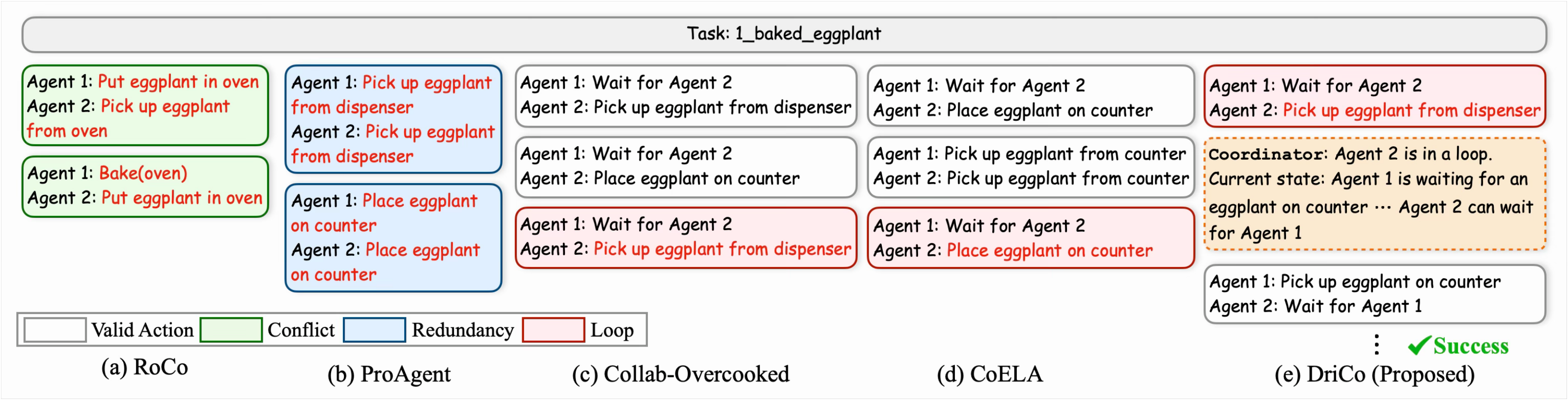}
    \vspace{-10pt}
    \caption{Qualitative case study on \texttt{Baked Eggplant} task. Box colors indicate coordination-status categories: gray denotes valid execution, green denotes conflict, blue denotes redundancy, and red denotes loop behavior.}
    \label{fig:case}
    \vspace{-7pt}
\end{figure*}
We evaluate whether DriCo maintains stable coordination over long horizons in multi-agent interactions. Accordingly, our experiments address three questions: 
(1) Does DriCo improve long-horizon task performance? 
(2) Does DriCo reduce coordination drift? 
(3) Which components contribute to performance? 
Additional results are provided in Appendix~\ref{appendix:additional_results} of our extended version~\cite{park2026drico}. 

\subsection{Experimental Setups}
\paragraph{Benchmark.}
We evaluate DriCo primarily on \textbf{LLM-Overcooked}, a new LLM-oriented benchmark for long-horizon multi-agent coordination. Built on Overcooked-AI~\cite{carroll2019utility}, it introduces language-conditioned goals, structured recipes, diverse layouts, and disjoint training and evaluation recipe sets (Figure~\ref{fig:benchmark}). We additionally evaluate DriCo on RoCoBench~\cite{10610855} to assess generalization beyond our proposed benchmark. Additional benchmark details are provided in Appendix~\ref{appendix:benchmarks} of our extended version~\cite{park2026drico}.

\paragraph{Dataset and Backbones.}
We train \texttt{Coordinator}, \texttt{Planner}, and \texttt{Actor} on trajectories generated from a unified simulation pipeline, and release the datasets for fair comparison. Our framework uses the instruction-tuned open-source models Qwen-2.5 7B~\cite{qwen25} and Llama-3.1 8B~\cite{meta_llama3}, trained on an NVIDIA RTX PRO 6000 Blackwell GPU. 
Details are in Appendices~\ref{appendix:data} and~\ref{appendix:model_structure} of our extended version~\cite{park2026drico}.

\paragraph{Metrics.}
We evaluate performance with success rate (SR) and progress completeness (PC) over three random seeds, measuring episode completion and partial recipe progress, respectively. Details are provided in Appendix~\ref{appendix:metric} of our extended version~\cite{park2026drico}.


\subsection{Baselines}
We compare DriCo with representative baselines.
Additional details are provided in Appendix~\ref{appendix:baseline} of our extended version~\cite{park2026drico}.

\begin{itemize}[leftmargin=*, topsep=0pt, itemsep=0pt]
\item \textbf{RoCo~\cite{10610855}:}
A dialogue-based joint-planning baseline in which agents refine plans using centralized environment feedback and plan validation, providing a comparison with repeated replanning.

\item \textbf{ProAgent~\cite{10.1609/aaai.v38i16.29710}:}
A teammate-aware planning baseline that infers intentions, maintains memory, and updates beliefs from observed behavior, enabling comparison with teammate modeling.

\item \textbf{Collab-Overcooked~\cite{sun-etal-2025-collab}:}
A domain-specific baseline using the original agent prompts for in-context coordination.

\item \textbf{CoELA~\cite{zhang2023building}:}
A learned modular embodied agent integrating perception, memory, communication, planning, and execution.
We use a fine-tuned model trained on agent-generated trajectories to compare DriCo with learned cooperation without a team-level drift objective.

\item \textbf{DriCo (Proposed):}
DriCo learns a drift-aware coordinator that constructs a shared context and reduces conflicts, redundant sub-goals, and looping behaviors over long horizons.
\end{itemize}

\subsection{Overall Performance Analysis}
On LLM-Overcooked, DriCo achieves the highest average SR and PC across both backbone models in Table~\ref{tab:overcooked_full}, with the largest gains on L1--L4. Although complete success remains limited on L5--L6, DriCo generally preserves more intermediate recipe progress than the baselines. On RoCoBench~\cite{10610855}, DriCo outperforms the strongest baseline, supporting its applicability beyond our proposed benchmark.

\subsection{Qualitative Case Studies}
\begin{figure}[t]
    \centering
    \includegraphics[width=\linewidth, trim=10pt 10pt 10pt 10pt, clip]{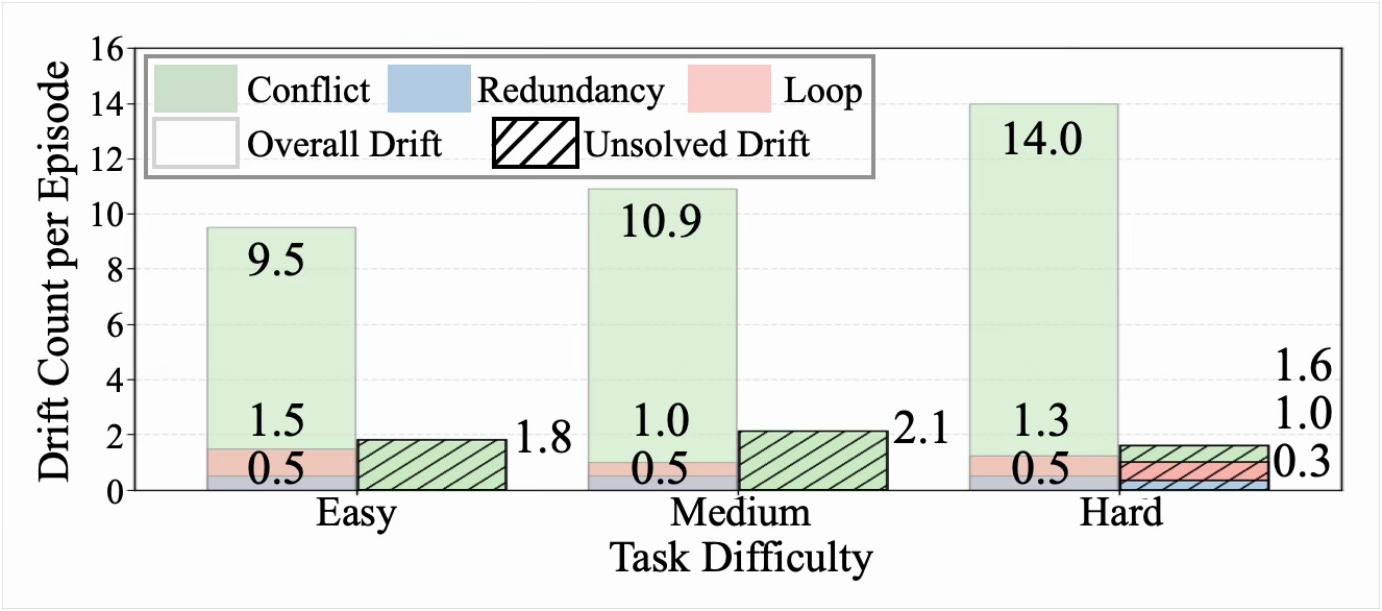}
    \vspace{-10pt}
    \caption{Coordination drift across task levels.
    Solid bars show detected conflict, redundancy, and loop drift; hatched bars show unresolved drift after \texttt{Coordinator} intervention.}
    \label{fig:result_coord_drift}
\end{figure}
We analyze representative coordination failures and recovery behaviors in the \texttt{Baked Eggplant} task. 
Figure~\ref{fig:case} compares baseline drift patterns with DriCo's recovery process. DriCo detects the loop state and triggers \texttt{Coordinator} intervention. In contrast, RoCo~\cite{10610855} produces conflicting actions, while ProAgent~\cite{10.1609/aaai.v38i16.29710} generates redundant ingredient-handling actions. Collab-Overcooked~\cite{sun-etal-2025-collab} and CoELA~\cite{zhang2023building} fall into repeated wait-and-place behaviors caused by unresolved task dependencies. In DriCo, \texttt{Coordinator} reconstructs the shared context, allowing one agent to retrieve the eggplant from the counter while the other waits for the handoff. 
This case shows that DriCo provides an explicit recovery mechanism that mitigates coordination drift.

\subsection{Coordination Drift Analysis}
To evaluate coordination quality, we measure detected and unresolved coordination drift across task-difficulty levels.
Figure~\ref{fig:result_coord_drift} decomposes detected drift into conflict $d_\ell^{\mathrm{conf}}$, redundancy $d_\ell^{\mathrm{red}}$, and loop behavior $d_\ell^{\mathrm{loop}}$, and reports unresolved drift after \texttt{Coordinator} intervention.
This analysis serves as a diagnostic of whether \texttt{Coordinator} corrects the intended failure modes.
Detected drift increases with task difficulty, but unresolved drift remains much lower.
This suggests that shared context and intervention resolve many long-horizon coordination failures before they propagate.

\subsection{Ablation Studies}
\begin{table}[t]
\centering
\scriptsize
\setlength{\tabcolsep}{3pt}
\begin{tabularx}{\linewidth}{
    >{\raggedright\arraybackslash}X|
    *{2}{>{\centering\arraybackslash}p{0.058\textwidth}}
    *{4}{>{\centering\arraybackslash}p{0.04\textwidth}}
}
\toprule
\textbf{Variant}
& \textbf{L1} & \textbf{L2} & \textbf{L3} & \textbf{L4} & \textbf{L5} & \textbf{L6} \\
\midrule

w/o Shared Context
& $70|75$ & $51|60$ & $45|51$ & $20|42$ & $0|31$ & $0|27$\\

w/o Intervention
& $92|96$ & $83|90$ & ${60|90}$ & $58|72$ & $0|24$ & \cellcolor{LightCyan}${0|40}$ \\

w/o Optimization
& \cellcolor{LightCyan}${100|100}$ & $92|96$ & $60|80$ & ${60|65}$ & $0|20$ & $0|30$  \\ 

\midrule

\textbf{DriCo (Proposed)}
& \cellcolor{LightCyan}$\mathbf{100|100}$ 
& \cellcolor{LightCyan}$\mathbf{100|100}$ 
& \cellcolor{LightCyan}$\mathbf{62|90}$ 
& \cellcolor{LightCyan}$\mathbf{82|86}$ 
& \cellcolor{LightCyan}$\mathbf{0|32}$ 
& ${0|39}$ \\
\bottomrule
\end{tabularx}
\caption{Ablation results on the Forced Coordination environment across task difficulty levels. 
Each entry reports Success Rate (SR) [\%] | Progress Completeness (PC) [\%].}
\label{tab:ablation_level_success}
\vspace{-5pt}
\end{table}
\paragraph{Coordinator Components.}
To assess the contribution of \texttt{Coordinator}'s components, we ablate shared context construction, intervention, and preference-based model training in the Forced Coordination environment.
As shown in Table~\ref{tab:ablation_level_success}, removing a component degrades performance.
The largest drop occurs without shared context, confirming its importance for maintaining team-level alignment.
Removing intervention reduces recovery from emerging drift during long-horizon execution, while removing preference-based optimization degrades performance on harder tasks, where coordinated context selection and drift-aware optimization become more critical.
Overall, these results show that the components are complementary and jointly enable robust coordination.

\paragraph{Q-Guided Preference Optimization.}
\begin{table}[t]
\centering
\scriptsize
\setlength{\tabcolsep}{3pt}
\begin{tabularx}{\linewidth}{
    >{\raggedright\arraybackslash}X|
    *{2}{>{\centering\arraybackslash}p{0.058\textwidth}}
    *{4}{>{\centering\arraybackslash}p{0.04\textwidth}}
}
\toprule
\textbf{Variant}
& \textbf{L1} & \textbf{L2} & \textbf{L3} & \textbf{L4} & \textbf{L5} & \textbf{L6} \\
\midrule
w/o Q-guided 
& \cellcolor{LightCyan}$100|100$ & $60|73$ & $40|85$ & $40|40$ & $0|28$ & $0|37$\\
\textbf{DriCo (Proposed)}
& \cellcolor{LightCyan}$\mathbf{100|100}$ 
& \cellcolor{LightCyan}$\mathbf{100|100}$ 
& \cellcolor{LightCyan}$\mathbf{62|90}$ 
& \cellcolor{LightCyan}$\mathbf{82|86}$ 
& \cellcolor{LightCyan}$\mathbf{0|32}$ 
& \cellcolor{LightCyan}$\mathbf{0|39}$ 
\\
\bottomrule
\end{tabularx}
\caption{Effect of Q-guided \texttt{Actor}.}
\label{tab:actor_q_guided}
\end{table}
We further examine the effect of Q-guided optimization for \texttt{Actor}. 
Table~\ref{tab:actor_q_guided} shows that removing Q-guided optimization degrades average performance, particularly on easy and medium tasks. These results indicate that sub-goal-conditioned value estimates help \texttt{Actor} produce more efficient action sequences for completing the assigned sub-goal.

\subsection{Intervention Effect Analysis}
\begin{figure}[t]
    \centering
    \includegraphics[width=\linewidth, trim=10pt 10pt 10pt 10pt, clip]{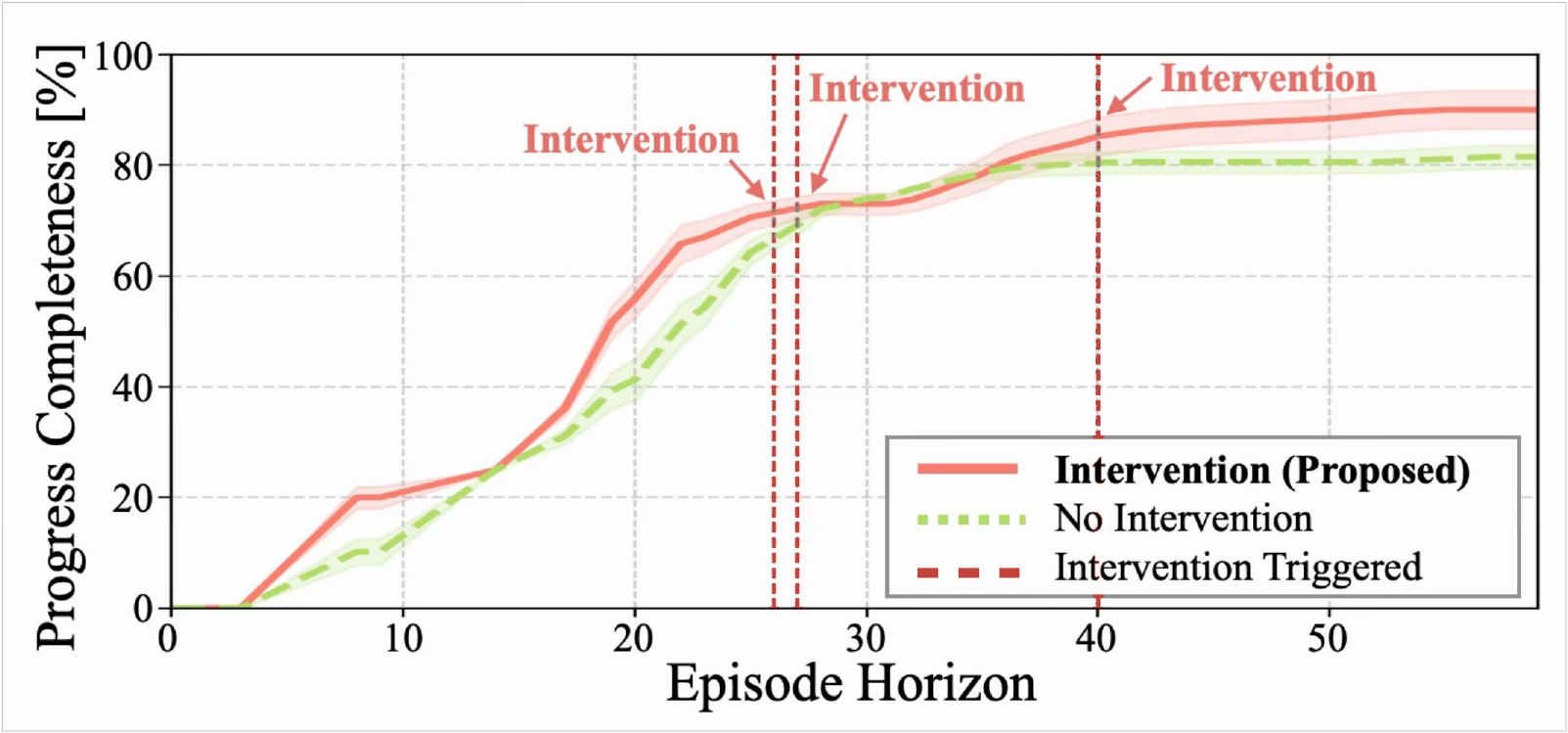}
    \vspace{-8pt}
    \caption{
    Effect of drift-aware intervention.
    Red solid and green dashed lines denote DriCo with and without intervention; red dashed vertical lines mark intervention triggers.
    }
    \label{fig:intervention}
    \vspace{-5pt}
\end{figure}
We further analyze whether intervention helps recover from coordination failures.
Figure~\ref{fig:intervention} shows progress completeness over the episode horizon, reporting the mean across three random seeds, with shading indicating one standard deviation.
DriCo improves more steadily after intervention-triggered points, whereas the no-intervention variant plateaus earlier, indicating that \texttt{Coordinator} restores progress by updating the shared context in high-drift states.

\section{Conclusions}
\label{sec:6_conclusions}
We propose \textbf{DriCo}, a drift-aware coordination framework that learns shared contexts from drift-derived preferences and selectively intervenes when coordination failures emerge. DriCo combines context-aware planning with Q-guided Actor optimization to translate team-level coordination into agent-level actions. We also introduce \textbf{LLM-Overcooked} for evaluating long-horizon language-based coordination across diverse layouts with disjoint training and evaluation recipe sets. Experiments show that DriCo improves performance while reducing unresolved conflicts, redundant sub-goals, and execution loops. These results demonstrate the value of using coordination drift to learn shared context and guide intervention in long-horizon LLM-based multi-agent systems.

\section*{Acknowledgments}
This work was partly supported by the Institute of Information \& Communications Technology Planning \& Evaluation (IITP) grant (No. RS-2026-25519475) and the National Research Foundation of Korea (NRF) grants (RS-2023-00278812, RS-2025-02214082, and RS-2026-25522801), funded by the Korean government (MSIT). The computing resources were partly supported by the Institute of Information \& Communications Technology Planning \& Evaluation (IITP, AI Computing Support Project for R\&D) grant funded by the Korean government (MSIT) (RS-2026-25505492).

\bibliography{aaai2027}

\clearpage
\onecolumn
\appendices
\raggedbottom

\begin{figure*}
{\Large[Supplementary Material]}\\
    \begin{center}
{\Huge Learning Coordination from Drift in LLM-Based Multi-Agent Systems}\\
\vspace{0.5cm}
{\large Sangeun Park*, Guhyeon Kang*, Minhae Kwon}
\end{center}
\end{figure*}

\appsection{Related Work}
\label{appendix:related_work}
\paragraph{Communication- and Orchestration-Centric Multi-Agent Systems}
A major line of work improves multi-agent collaboration by structuring how agents exchange information and organize their interactions~\cite{li2025llmassisted, liu2024reasoning}.
LLM-based agents communicate observations, intentions, intermediate reasoning, and role-specific information through natural language~\cite{NEURIPS2024_fa54b0ed, im2026posthoc}.
Communication-centric methods further determine which agents should communicate, how information should propagate, and which messages should be retained~\cite{leong-etal-2025-amas, shen-etal-2025-understanding, zhang2025cut}.
These methods primarily improve information routing and communication efficiency, particularly when repeated dialogue becomes costly over long horizons~\cite{sun-etal-2025-collab,  zhang2025cut}.

A related direction organizes collaboration through centralized coordination, predefined role-based workflows, modular agent components, or dynamically evolving orchestration~\cite{dang2025multiagentcollaborationevolvingorchestration, hong2024metagpt, zhang2023building, li2025incontext, NEURIPS2024_7d6e85e8, 10610981}.
Their primary targets are typically agent routing, communication topology, message relevance, or workflow organization, with coordination expected to emerge from the resulting interaction structure.
DriCo also employs coordinator-mediated information aggregation and learns the content of the shared context by comparing the coordination failures induced by alternative contexts, thereby providing direct supervision for generating mutually compatible and non-redundant sub-goals.

\paragraph{Planning-Centric Coordination}
Planning-centric approaches improve collaboration through strategic deliberation, teammate modeling, task decomposition, plan validation, and execution-time revision~\cite{sun-etal-2025-collab, 10.5555/3692070.3693936, wang-etal-2025-beyond, zhou-etal-2025-efficient, fed-ade, 11247340, 10611496}.
Related benchmarks evaluate whether agents can anticipate teammates, reason strategically, and construct effective long-horizon plans~\cite{yao2025spinbench}.
These methods primarily target plan correctness, sub-task feasibility, strategic decision quality, or final task completion.

Improved planning can induce effective coordination, but locally plausible plans may still assign incompatible responsibilities, duplicate unnecessary work, or repeatedly revisit ineffective behaviors as task and agent states evolve.
Thus, persistent compatibility across successive agent sub-goals generally remains an indirect consequence of planning quality.
DriCo complements planning-centric methods by evaluating the joint sub-goals induced by each shared context.
Its \texttt{Planners} generate agent-specific sub-goals from local observations, roles, and shared context, while conflict and unnecessary redundancy provide explicit feedback for training \texttt{Coordinator}.
The distinction is therefore between improving individual plans and learning which shared context makes the resulting collection of plans mutually compatible.

\paragraph{Learning and Reinforcement Learning for Multi-Agent Coordination}
Learning-based agent frameworks and cooperative reinforcement learning optimize agent or team behavior using environment rewards, task success, value estimates, or preference signals~\cite{park2026multi2hierarchicalmultiagentdecisionmaking, NEURIPS2024_1588dc2b, lee2026ai, lee2025temporaldistanceawaretransitionaugmentation, kangcikm, kangneurips, xi2026agentgymrl}.
Team-level rewards and centralized training can encourage cooperative behavior because conflicts, inefficient actions, and coordination failures often reduce accumulated task return.
Value- or preference-based optimization can also improve individual planning and execution decisions~\cite{fengpeiyuan2024agile, ma2025coevolvingyoufinetuningllm, NEURIPS2024_a06e129e, liu-etal-2025-demac, wu-ito-2025-hidden}.

Despite these advances, task return and coordination quality are not identical learning targets~\cite{wang-etal-2025-implicit}.
Low return may result from environmental difficulty, poor low-level execution, planning errors, or team-level misalignment, while conflicts and redundant assignments can emerge before their consequences appear in delayed task rewards.
Task-return supervision can therefore be sparse or ambiguous for identifying which shared context should guide agents at a particular planning step.

DriCo does not replace task-return or value-based optimization.
Its low-level \texttt{Actor} uses sub-goal-conditioned value estimates to improve action execution, while its team-level \texttt{Coordinator} is trained with a separate coordination objective.
For the same coordination input, DriCo compares candidate shared contexts according to the conflict and unnecessary redundancy of their induced joint sub-goals.
These observable failures provide downstream-grounded preferences over shared contexts rather than ranking complete trajectories solely by accumulated environment return.
During execution, the full coordination drift signal additionally incorporates progress-free loops and determines when the shared context and affected agents' sub-goals should be selectively revised.

\newpage
\appsection{Additional Theoretical Analysis and Proofs}
\label{appendix:theoretical_analysis}

\appsubsection{Coordinator-Based Operationalization of Coordination Drift}
\label{appendix:def}
Coordination drift captures recurring failures that arise when agent-level decisions no longer support mutually compatible and progress-making team behavior. We characterize coordination drift
through three components: conflict, unnecessary redundancy, and progress-free execution loops. These components are not restricted to LLM-Overcooked; they represent general coordination failures that can arise in long-horizon multi-agent interaction.

\paragraph{\texttt{Coordinator} critique mode.}
In addition to generating the shared context, \texttt{Coordinator} evaluates candidate joint sub-goals through a critique mode. The critique mode uses the same \texttt{Coordinator} model and parameters
$\pi_{\theta_{\mathrm{crd}}}$, but applies a distinct instruction that requests a structured assessment of the current coordination state.

At planning step $\ell$, let $\mathbf{g}_{\ell}
=
(g_{\ell,1},\ldots,g_{\ell,N})$ denote the candidate joint sub-goals, let $\mathbf{c}_{\ell}$ denote the current shared context, and let $\mathbf{h}_{\ell}$ denote the recent execution history up to environment timestep $\tau_{\ell}$. 
The critique output is written as
\begin{align}
\bigl(
d_{\ell}^{\mathrm{conf}},
d_{\ell}^{\mathrm{red}},
d_{\ell}^{\mathrm{loop}}
\bigr)
=
\pi_{\theta_{\mathrm{crd}}}^{\mathrm{crit}}
\bigl(
\mathbf{g}_{\ell},
\mathbf{c}_{\ell},
\mathbf{h}_{\ell}
\bigr),
\label{eq:coordinator_critique}
\end{align}
where $\pi_{\theta_{\mathrm{crd}}}^{\mathrm{crit}}$ denotes the critique mode of the same \texttt{Coordinator} policy.

During preference construction, \texttt{Coordinator} evaluates the joint sub-goals induced by each candidate shared context. During execution, it applies the same critique procedure to determine whether intervention is required and which agents should regenerate their sub-goals.

\paragraph{Domain-adaptable drift components.}
Conflict captures candidate sub-goals that cannot be jointly carried out under the current team state, task dependencies, or resource conditions. Redundancy captures semantically equivalent sub-goals whose simultaneous execution provides no additional task progress. Loop captures repeated execution patterns that do not advance a task milestone over a recent history window.

In LLM-Overcooked, \texttt{Coordinator} assesses these conditions from the agents' proposed sub-goals, the shared summary of object and station states, recipe dependencies, role responsibilities, and recent
action histories. In another domain, the same critique structure can be applied to domain-relevant resources, dependencies, and progress conditions without changing the coordination objective or intervention procedure.

\begin{table}[h]
\centering
\small
\label{tab:drift_general_components}
\begin{tabular}{
p{0.17\linewidth}
p{0.39\linewidth}
p{0.34\linewidth}}
\toprule
Component &
Domain-independent condition &
LLM-Overcooked assessment \\
\midrule
Conflict &
Candidate sub-goals are not jointly feasible because of incompatible
resource use, temporal dependencies, or mutually blocking intentions. &
\texttt{Coordinator} determines whether the proposed object, station,
or recipe-dependent operations can be jointly executed. \\
\midrule
Redundancy &
Multiple agents pursue semantically equivalent sub-goals for which one
execution is sufficient to make progress. &
\texttt{Coordinator} compares normalized action--object--target
intentions and determines whether duplicate execution is unnecessary. \\
\midrule
Loop &
Recent execution repeatedly follows similar action patterns without
advancing a task milestone. &
\texttt{Coordinator} identifies repeated waiting, failed pickup,
pick--place, or handoff patterns without recipe progress. \\
\bottomrule
\end{tabular}
\caption{Domain-adaptable interpretation of coordination drift
components.}
\end{table}

\paragraph{Trigger and planning drift.}
Following Definition~\ref{definition_4.1}, the trigger drift is defined as
\begin{align}
D_{\ell}^{\mathrm{trig}}
=
\lambda_c d_{\ell}^{\mathrm{conf}}
+
\lambda_r d_{\ell}^{\mathrm{red}}
+
\lambda_l d_{\ell}^{\mathrm{loop}},
\label{eq:d_t_appendix}
\end{align}
where $\lambda_c,\lambda_r,\lambda_l\geq0$ determine the relative contribution of the three components. Intervention is triggered when $D_{\ell}^{\mathrm{trig}}>\delta$.

For revision within the current planning step, we use
\begin{align}
D_{\ell}^{\mathrm{plan}}
=
\lambda_c d_{\ell}^{\mathrm{conf}}
+
\lambda_r d_{\ell}^{\mathrm{red}}.
\label{eq:d_plan_appendix}
\end{align}
The planning drift excludes loop drift because the loop component depends on actions executed before $\tau_{\ell}$ and therefore cannot be observed as resolved merely by resampling the current candidate
sub-goals. Instead, loop drift triggers at least one recovery revision and is evaluated again after subsequent actions advance the execution history.

\paragraph{Conflict.}
Conflict drift measures pairwise incompatibility between candidate
sub-goals under the current shared context:
\begin{align}
d_{\ell}^{\mathrm{conf}}
=
\sum_{i<j}
\phi_g
\bigl(
g_{\ell,i},
g_{\ell,j},
\mathbf{c}_{\ell}
\bigr).
\label{eq:conf_appendix}
\end{align}
Here, $\phi_g(g_{\ell,i},g_{\ell,j},\mathbf{c}_{\ell})=1$ when \texttt{Coordinator}'s critique determines that the two sub-goals cannot be jointly executed under the current coordination state, and it is zero otherwise.

Examples include agents proposing incompatible operations on the same object or station, one agent requiring a resource currently held or blocked by another agent, mutually inconsistent handoff directions, or sub-goals that violate the current recipe dependency order. The critique output identifies both the conflicting pair and the agents whose responsibilities should be revised.

\paragraph{Redundancy.}
Redundancy drift measures unnecessary duplication among the candidate
sub-goals:
\begin{align}
d_{\ell}^{\mathrm{red}}
=
\sum_{i<j}
\mathds{1}
\left[
\kappa(g_{\ell,i})
=
\kappa(g_{\ell,j})
\right]
\phi_r
\bigl(
g_{\ell,i},
g_{\ell,j},
\mathbf{c}_{\ell}
\bigr).
\label{eq:red_appendix}
\end{align}
The function $\kappa(\cdot)$ denotes the canonical task intention assigned by \texttt{Coordinator} during critique. In LLM-Overcooked, the canonical intention summarizes the action, object, source, and target expressed by a natural-language sub-goal.
For example,
``pick up an eggplant from the counter'' and
``retrieve the eggplant placed on the counter''
may both correspond to the same canonical intention.

Matching canonical intentions alone are insufficient to establish unnecessary redundancy. The term $\phi_r(g_{\ell,i},g_{\ell,j},\mathbf{c}_{\ell})$ equals one only when \texttt{Coordinator} determines that a single execution is sufficient for the current task progress. 
Therefore, similar sub-goals are not counted as redundant when they refer to distinct task instances, multiple required ingredients, or an operation that genuinely requires simultaneous participation by multiple agents.

When a sub-goal is too ambiguous to assign a reliable canonical intention, \texttt{Coordinator} marks it as
\texttt{unknown}. Such a sub-goal is not counted as redundant unless the critique explicitly identifies the same recoverable action--object--target intention in both proposals. This conservative criterion prevents underspecified language from being automatically treated as duplication.

\paragraph{Loop.}
Loop drift captures repeated low-level execution that fails to advance the task. For each agent, \texttt{Coordinator} examines a recent history window of length $k$:
\begin{align}
d_{\ell}^{\mathrm{loop}}
=
\sum_{i=1}^{N}
\mathds{1}
\left[
\mathrm{Loop}
\bigl(
a_{\tau_{\ell}-k:\tau_{\ell}-1,i}
\bigr)
\right].
\label{eq:loop_appendix}
\end{align}
When fewer than $k$ actions are available, the window is truncated to the executed history. Although the shared context and progress summary are omitted from the notation for brevity, they are also provided to \texttt{Coordinator} when the loop judgment is produced.

The predicate $\mathrm{Loop}(\cdot)$ represents the structured loop judgment returned by \texttt{Coordinator}. It equals one when the recent execution contains a repeated action or recurring action pattern without completion of a new task milestone. Representative examples include repeated waiting, repeated failed pickup attempts, and pick--place cycles that leave the relevant task state unchanged.

Repeated behavior is not classified as a loop when it corresponds to a valid dependency wait or a pending environment process represented in the shared context. This distinction prevents necessary waiting,
such as waiting for another agent's handoff or for a cooking process to finish, from being treated as coordination failure.

\paragraph{Active drift types and affected agents.}
The active drift-type set is defined by
\begin{align}
\mathcal{M}_{\ell}
=
\left\{
m\in
\{\mathrm{conf},\mathrm{red},\mathrm{loop}\}
\;\middle|\;
d_{\ell}^{m}>0
\right\}.
\label{eq:active_drift_types}
\end{align}
The affected-agent set $\mathcal{I}_{\ell}^{\mathrm{aff}}$ contains the agents whose sub-goals or responsibilities are identified by \texttt{Coordinator} as contributing to the active failure modes.
For conflict, this generally includes the agents involved in an incompatible pair. 
For redundancy, \texttt{Coordinator} determines which duplicated assignment should be revised while retaining a necessary assignment. For loop, it identifies the looping agent and, when appropriate, the teammate whose unresolved dependency is preventing progress.

After each revision, \texttt{Coordinator} re-evaluates $D_{\ell}^{\mathrm{plan}}$, $\mathcal{M}_{\ell}$, and $\mathcal{I}_{\ell}^{\mathrm{aff}}$, because the regenerated sub-goals may resolve the original failure or introduce a different incompatibility. The revision process terminates when $D_{\ell}^{\mathrm{plan}}\leq\delta_{\mathrm{plan}}$ or when the maximum number of revisions $K$ is reached. If the planning-drift threshold is not satisfied within $K$ revisions, DriCo proceeds with the final revised sub-goals.


\appsubsection{Proof of Theorem 2}\label{appendix:4.1}
Let $g^{\star}_{\ell,-i}$ denote the reference sub-goals of agents other than agent $i$ at planning step $\ell$.
By the chain rule of conditional entropy,
\begin{align}
    H(g^{\star}_{\ell,-i}, \mathbf{c}_\ell \mid o_{\tau_\ell,i})
    &=
    H(\mathbf{c}_\ell \mid o_{\tau_\ell,i})
    +
    H(g^{\star}_{\ell,-i} \mid o_{\tau_\ell,i}, \mathbf{c}_\ell),
\end{align}
and equivalently,
\begin{align}
    H(g^{\star}_{\ell,-i}, \mathbf{c}_\ell \mid o_{\tau_\ell,i})
    &=
    H(g^{\star}_{\ell,-i} \mid o_{\tau_\ell,i})
    +
    H(\mathbf{c}_\ell \mid g^{\star}_{\ell,-i}, o_{\tau_\ell,i}).
\end{align}
Equating the two expressions gives
\begin{align}
    H(g^{\star}_{\ell,-i} \mid o_{\tau_\ell,i}, \mathbf{c}_\ell)
    =
    H(g^{\star}_{\ell,-i} \mid o_{\tau_\ell,i})
    -
    \Big(
    H(\mathbf{c}_\ell \mid o_{\tau_\ell,i})
    -
    H(\mathbf{c}_\ell \mid g^{\star}_{\ell,-i}, o_{\tau_\ell,i})
    \Big).
\end{align}
The term in parentheses is the conditional mutual information.
\begin{align}
    I(g^{\star}_{\ell,-i}; \mathbf{c}_\ell \mid o_{\tau_\ell,i})
    =
    H(\mathbf{c}_\ell \mid o_{\tau_\ell,i})
    -
    H(\mathbf{c}_\ell \mid g^{\star}_{\ell,-i}, o_{\tau_\ell,i})
\end{align}
Since conditional mutual information is nonnegative, we have
\begin{align}
    H(g^{\star}_{\ell,-i}\mid o_{\tau_\ell,i}, \mathbf{c}_\ell)
    &=
    H(g^{\star}_{\ell,-i}\mid o_{\tau_\ell,i})
    -
    I(g^{\star}_{\ell,-i}; \mathbf{c}_\ell \mid o_{\tau_\ell,i})
    \\
    &\le
    H(g^{\star}_{\ell,-i}\mid o_{\tau_\ell,i}).
\end{align}
Because $\exp(\cdot)$ is monotonically increasing, exponentiating both sides yields
\begin{align}
    \mathrm{PPL}(g^{\star}_{\ell,-i} \mid o_{\tau_\ell,i}, \mathbf{c}_\ell)
    \le
    \mathrm{PPL}(g^{\star}_{\ell,-i} \mid o_{\tau_\ell,i}).
\end{align}
Thus, conditioning on the shared context cannot increase the perplexity over teammates' reference sub-goals.
The inequality is strict when
$I(g^{\star}_{\ell,-i}; \mathbf{c}_\ell \mid o_{\tau_\ell,i})>0$.

\noindent\textit{\textbf{Remark.}}
This result should be interpreted as an information-theoretic motivation for using shared context, rather than a framework-specific guarantee.
Under partial observability, an agent's local observation alone may be insufficient to infer the reference sub-goals of its teammates.
When the shared context contains coordination-relevant information aggregated from multiple agents, conditioning on $\mathbf{c}_\ell$ can reduce uncertainty over $g^{\star}_{\ell,-i}$.
The amount of reduction is characterized by the conditional mutual information
$I(g^{\star}_{\ell,-i}; \mathbf{c}_\ell \mid o_{\tau_\ell,i})$.

\newpage

\appsection{Model Training Process}
\label{appendix:training}

We provide additional details on \texttt{Coordinator} preference construction, actor-side critic learning, agent-specific reward, and \texttt{Actor} preference construction.

\paragraph{Coordinator Preference Construction.}
For each coordination state $\mathbf{x}_\ell=(\{o_{\tau_\ell,i}\}_{i=1}^{N},\{g_{\ell-1,i}\}_{i=1}^{N})$, we construct a candidate shared-context set $\mathcal{B}^{\mathrm{crd}}_\ell=\{\mathbf{c}^{(m)}_\ell\}_{m=1}^{M_{\mathrm{crd}}}$. The candidate set contains the reference context from successful trajectories, contexts sampled from \texttt{Coordinator} policy, and controlled counterfactual variants. 
These variants modify coordination-relevant information, including task-progress summaries, dependency status, and responsibility or resource allocation. They are designed to expose \texttt{Coordinator} to plausible misalignment patterns that may arise during long-horizon interaction, such as stale progress information, ambiguous responsibilities, duplicated assignments, resource contention, or outdated recovery information.

Importantly, the source of a candidate context is not used as its preference label. A reference context is not automatically treated as preferred, and a counterfactual variant is not automatically treated as dispreferred. Instead, each candidate is evaluated according to its downstream effect on planning. Specifically, for each candidate context $\mathbf{c}^{(m)}_\ell$, we condition \texttt{Planner} on $\mathbf{c}^{(m)}_\ell$ and generate the corresponding joint sub-goals. We then compute the induced planning drift $D_\ell^{\mathrm{plan}}(\mathbf{c}^{(m)}_\ell)$ from these sub-goals and define
\[
s(\mathbf{c}^{(m)}_\ell)=-D_\ell^{\mathrm{plan}}(\mathbf{c}^{(m)}_\ell).
\]
The loop component is excluded from candidate-context ranking because it is determined by previously executed actions and is therefore identical across candidate contexts at the same planning step.


We rank candidate contexts by $s(\mathbf{c}^{(m)}_\ell)$ and construct pairwise preferences $(\mathbf{c}^w_\ell,\mathbf{c}^l_\ell)$ such that $s(\mathbf{c}^w_\ell)>s(\mathbf{c}^l_\ell)$.
The policy-sampled candidates are generated by the SFT-initialized \texttt{Coordinator}, and all preference pairs are constructed offline before preference optimization.
The resulting tuples $(\mathbf{x}_\ell,\mathbf{c}^w_\ell,\mathbf{c}^l_\ell)$ form $\mathcal{D}_{\mathrm{crd}}$.
Thus, \texttt{Coordinator} is optimized to select shared contexts that induce coordinated downstream sub-goals.

\paragraph{\texttt{Actor} Input and Valid Action Set.}
At planning step $\ell$, \texttt{Planner} produces an accepted sub-goal $g_{\ell,i}$ for agent $i$.
During the execution segment following planning step $\ell$, \texttt{Actor} receives the local observation and active sub-goal as input,
$\zeta_{t,i}=(o_{t,i},g_{\ell,i})$, where $t$ denotes the environment timestep.
At execution time, \texttt{Actor} generates an action:
$a_{t,i}\sim \pi_{\theta_i}(\cdot\mid \zeta_{t,i})$.
We use $\mathcal{A}^{\mathrm{valid}}_{t,i}$ to denote the set of primitive actions that are executable in the environment at timestep $t$.
This set is used to judge whether the generated action is valid, rather than as an explicit action menu given to the model.
If the generated action is not in $\mathcal{A}^{\mathrm{valid}}_{t,i}$, it is treated as an invalid action and penalized by the agent-specific reward.

\paragraph{Agent-Specific Reward.}
The agent-specific reward $r^{\mathrm{agent}}_{t,i}$ is designed to train \texttt{Actor} to execute valid actions and emit the termination signal when the assigned sub-goal is completed or detected as infeasible.
At each environment timestep, the actor output is categorized as a normal action, a valid termination signal, an invalid termination signal, or an invalid action.
We define the reward as follows.
\[
r^{\mathrm{agent}}_{t,i}
=
\begin{cases}
0, & \text{correct \texttt{<done>} after sub-goal completion or detected infeasibility},\\
-10, & \text{incorrect \texttt{<done>} before sub-goal completion},\\
-3, & \text{invalid action},\\
-1, & \text{valid primitive action}.
\end{cases}
\]
This reward encourages the actor to complete the assigned sub-goal with valid actions, avoid invalid commands, and emit \texttt{<done>} only after completion or detected infeasibility. A sub-goal is considered infeasible when it is invalid under the action interface, already resolved, delegated to another agent, or no longer executable under the updated observation.

\paragraph{Critic Learning.}
Each agent maintains a sub-goal-conditioned action-value function
$Q_{\omega_i}(\zeta_{t,i},a_{t,i})$, which estimates the utility of executing primitive action $a_{t,i}$ under the current observation and active sub-goal.
Here, $\mathcal{A}^{\mathrm{valid}}_{t,i}$ denotes the finite set of environment-executable actions available to agent $i$ at timestep $t$.
This set is determined by the simulator state, such as the agent's position, held object, accessible objects, and station states. Although \texttt{Actor} is implemented as an LLM, the critic is defined over this finite symbolic action interface rather than over the unconstrained natural-language generation space.

For each transition $(\zeta_{t,i},a_{t,i},r^{\mathrm{agent}}_{t,i},\zeta_{t+1,i},d_{t,i})\in \mathcal{D}_{\mathrm{act}}$, where $d_{t,i}$ indicates whether the current sub-goal terminates, we train the critic with a Bellman regression loss.
Using a target critic $\bar{Q}_{\omega_i}$, the target value is
\begin{align}
y_{t,i}
=
r^{\mathrm{agent}}_{t,i}
+
\gamma(1-d_{t,i})
\max_{a'\in \mathcal{A}^{\mathrm{valid}}_{t+1,i}}
\bar{Q}_{\omega_i}(\zeta_{t+1,i},a').
\label{eq:critic_target}
\end{align}
The maximization in \eqref{eq:critic_target} is tractable because $\mathcal{A}^{\mathrm{valid}}_{t+1,i}$ is an enumerable finite set of environment-executable actions. At execution time, the LLM-generated action is parsed into this symbolic interface; outputs that cannot be parsed as valid actions are treated as invalid actions and penalized through $r^{\mathrm{agent}}_{t,i}$.

The critic is optimized by minimizing
\begin{align}
\mathcal{L}_{Q}(\omega_i)
=
\mathbb{E}_{\mathcal{D}_{\mathrm{act}}}
\left[
\left(
Q_{\omega_i}(\zeta_{t,i},a_{t,i}) - y_{t,i}
\right)^2
\right].
\label{eq:critic}
\end{align}
The target critic is updated by Polyak averaging
\begin{align}
\bar{\omega}_i
\leftarrow
\tau_Q \omega_i + (1-\tau_Q)\bar{\omega}_i,
\end{align}
where $\tau_Q$ is the target update coefficient.

\paragraph{\texttt{Actor} Preference Construction.}
During training, we sample $M_{\mathrm{cand}}$ candidate outputs from the actor policy for each input $\zeta_{t,i}$.
\[
\mathcal{B}_{t,i}
=
\{a^{(1)}_{t,i},\ldots,a^{(M_{\mathrm{cand}})}_{t,i}\},
\qquad
a^{(m)}_{t,i}\sim \pi_{\theta_i}(\cdot\mid \zeta_{t,i})
\]
Each candidate is parsed into the environment action interface and checked against $\mathcal{A}^{\mathrm{valid}}_{t,i}$.
Invalid candidates receive the invalid-action penalty.
We then use the critic to select the preferred and less-preferred candidates.
\[
a^w_{t,i}
=
\arg\max_{a\in \mathcal{B}_{t,i}}
Q_{\omega_i}(\zeta_{t,i},a),
\qquad
a^l_{t,i}
=
\arg\min_{a\in \mathcal{B}_{t,i}}
Q_{\omega_i}(\zeta_{t,i},a)
\]
The resulting pair $(a^w_{t,i},a^l_{t,i})$ is used as an action preference for Eq.~\eqref{eq:actor}.
At execution time, no candidate comparison is performed; \texttt{Actor} generates a single action conditioned on $\zeta_{t,i}$.

\newpage

\appsection{Communication Cost Analysis}\label{appendix:communication}
\appsubsection{Derivation of Communication Cost Analysis}
\label{appendix:communication_cost}

We analyze the communication complexity over one episode.
Let $T$ denote the episode horizon, $N$ the number of environment-interacting agents, and $H$ the number of \texttt{Coordinator} invocations per episode.
Let $K_{\mathrm{disc}}$ be the maximum pairwise message size, $K_{\mathrm{up}}$ the maximum agent-to-coordinator message size, and $K_{\mathrm{coor}}$ the maximum coordinator-to-agent shared-context message size.

For dense pairwise discussion, we suppose that every pair of agents exchanges messages at each timestep.
This induces a complete pairwise communication graph with
\begin{align}
    \binom{N}{2} = \frac{N(N-1)}{2}
\end{align}
unordered communicating pairs per timestep.
Since each pairwise message has size at most $K_{\mathrm{disc}}$, the per-timestep communication cost is
\begin{align}
    \mathcal{O}(N^2 K_{\mathrm{disc}}).
\end{align}
Over $T$ timesteps, the total communication cost is
\begin{align}
    C_{\mathrm{disc}} = \mathcal{O}(T N^2 K_{\mathrm{disc}}).
\end{align}

For coordinator-mediated communication, \texttt{Coordinator} is invoked only during sub-goal planning or \texttt{Actor}-triggered recovery.
At each invocation, each agent sends local information to \texttt{Coordinator}, incurring an uplink cost of
\begin{align}
    \mathcal{O}(N K_{\mathrm{up}}).
\end{align}
Then, \texttt{Coordinator} sends the shared context or agent-specific coordination information back to the agents, incurring a downlink cost of
\begin{align}
    \mathcal{O}(N K_{\mathrm{coor}}).
\end{align}
Thus, the per-invocation communication cost is
\begin{align}
    \mathcal{O}\!\left(N(K_{\mathrm{up}}+K_{\mathrm{coor}})\right).
\end{align}
Aggregating over $H$ invocations gives
\begin{align}
    C_{\mathrm{coor}}
    =
    \mathcal{O}\!\left(HN(K_{\mathrm{up}}+K_{\mathrm{coor}})\right).
\end{align}

This analysis does not require $K_{\mathrm{coor}}$ to be independent of $N$; if the shared-context message grows with the number of agents, that dependence is captured through $K_{\mathrm{coor}}$.
Therefore, DriCo should be interpreted as reducing repeated dense pairwise exchange through sparse coordinator-mediated communication rather than as unconditionally changing the asymptotic dependence on $N$.
In practice, when $H \ll T$, DriCo reduces communication relative to discussion-based coordination that performs dense pairwise exchange at every timestep.

\appsubsection{Analysis of Coordinator Invocation Frequency}
\label{appendix:coord_invocation}
To empirically quantify the invocation factor $H$ in the coordinator-mediated communication cost $C_{\mathrm{coor}}=\mathcal{O}\!\left(HN(K_{\mathrm{up}}+K_{\mathrm{coor}})\right)$ derived in Section~\ref{sec:communication_cost}, we measure the number of \texttt{Coordinator} invocations per episode.
Here, $H$ denotes the number of \texttt{Coordinator} invocations, while $T$ denotes the episode horizon.
Because dense communication incurs communication at every timestep, the ratio $H/T$ indicates how frequently DriCo performs coordinator-mediated communication relative to per-timestep exchange.

\begin{table}[h]
\centering
\small
\setlength{\tabcolsep}{4pt}
\begin{tabular}{l|cccccc|c}
\toprule
Metric & Easy & Medium & Hard \\
\midrule
\texttt{Coordinator} invocations $H$
& $43.2 \pm 9.6$
& $47.9 \pm 27.7$
& $59.7 \pm 8.7$ \\
Invocation ratio $H/T$
& $0.36$
& $0.40$
& $0.50$ \\
\bottomrule
\end{tabular}
\caption{Coordinator invocation frequency in the \texttt{Forced Coordination} using Qwen-2.5 7B.}
\label{tab:coord_invocation}
\end{table}
Table~\ref{tab:coord_invocation} reports the average \texttt{Coordinator} invocation count across task difficulty levels.
Given the episode horizon $T=120$, the mean normalized invocation counts $H/T$ are approximately $0.36$, $0.40$, and $0.50$ for the easy, medium, and hard tasks, respectively.
These ratios indicate that the total number of \texttt{Coordinator} invocations remains below the number of primitive timesteps.
The invocation frequency increases with task difficulty because longer dependency chains and more frequent recovery events require additional shared-context updates. 
Nevertheless, $H<T$ across all difficulty levels, empirically supporting the temporal sparsity underlying the communication cost $\mathcal{O}\!\left(HN(K_{\mathrm{up}}+K_{\mathrm{coor}})\right)$ compared with the per-timestep dense communication cost $\mathcal{O}(TN^{2}K_{\mathrm{disc}})$.
This analysis quantifies the reduction in communication frequency, while the total communication cost additionally depends on the relative message sizes $K_{\mathrm{up}}$, $K_{\mathrm{coor}}$, and $K_{\mathrm{disc}}$.

\newpage
\appsection{Benchmark: LLM-Overcooked}\label{appendix:benchmarks}
\appsubsection{Benchmark Overview}
LLM-Overcooked extends Overcooked-AI~\cite{carroll2019utility} for training and evaluating LLM-based multi-agent systems in long-horizon collaborative tasks. 
Unlike the original Overcooked-AI~\cite{carroll2019utility} setting, which is primarily designed for low-level policy learning, LLM-Overcooked exposes task goals, recipes, observations, and coordination-relevant information through natural language or structured textual descriptions. LLM-Overcooked uses two environment-interacting agents. The two agents are assigned the roles of \textit{Chef} and \textit{Assistant}; the assigned roles remain fixed throughout an episode.

\begin{figure}[h]
    \includegraphics[width=\columnwidth, trim=10pt 10pt 10pt 15pt, clip]{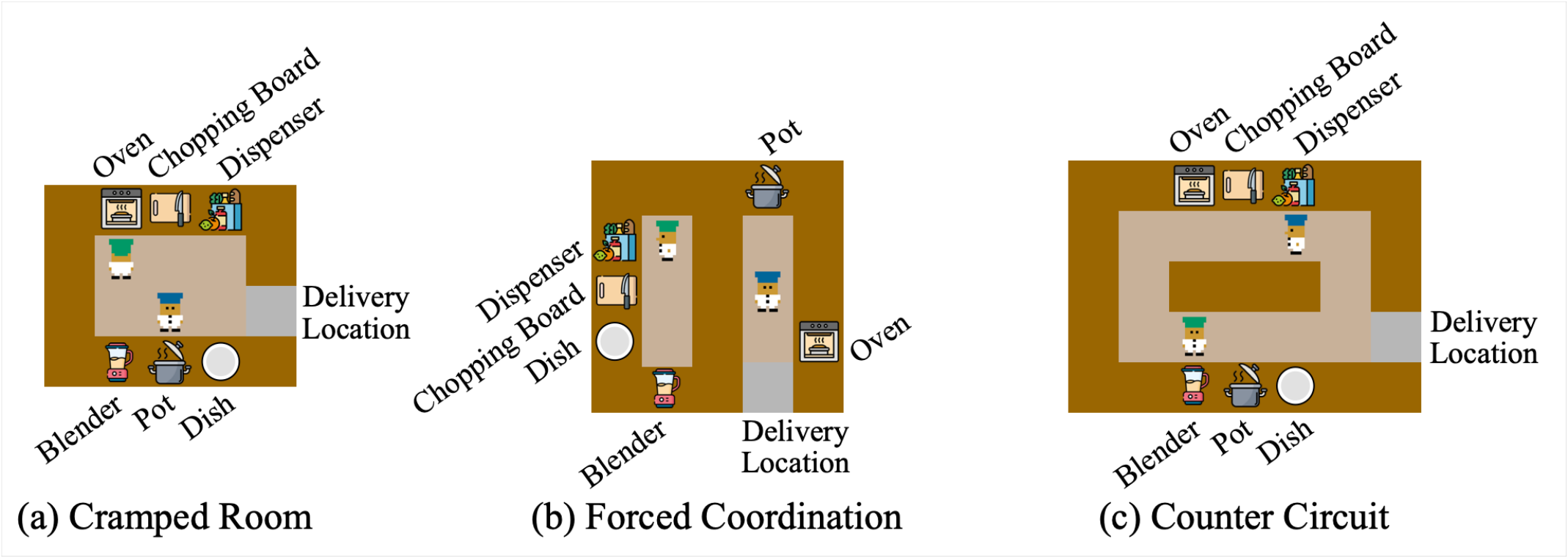}
    \centering
    \caption{Example layouts in LLM-Overcooked. (a) Cramped Room, (b) Forced Coordination, and (c) Counter Circuit. }
    \label{appendix:fig:benchmarks}
\end{figure}

As shown in Figure~\ref{appendix:fig:benchmarks}, we design diverse layouts that induce different coordination patterns and failure modes in long-horizon interaction.

\paragraph{(a) Cramped Room.}
In this layout, key objects such as ingredients, cooking stations, and delivery locations are densely placed within a limited space. 
Multiple agents have overlapping access to most objects, meaning that action capabilities are largely shared rather than strictly separated. 
While this flexibility allows agents to substitute for each other, it also increases the likelihood of redundant work and interference, such as multiple agents attempting to pick up the same ingredient or blocking each other's paths. 
This layout primarily evaluates the ability to avoid redundancy and resolve conflicts under high spatial contention.

\paragraph{(b) Forced Coordination.}
In contrast, this layout enforces a clear division of labor by spatially separating key resources. 
For example, ingredient sources, preparation areas, and delivery points are distributed across different regions, requiring agents to perform complementary roles. 
Individual agents cannot complete tasks independently, and successful execution requires explicit handoffs (e.g., one agent prepares ingredients while another delivers dishes). 
This setting evaluates inter-agent dependency handling, and the ability to maintain consistent coordination over multi-step workflows.

\paragraph{(c) Counter Circuit.}
This layout introduces a central counter that acts as an intermediate buffer for coordination. 
Agents must place and retrieve items through this shared counter, which mediates indirect interaction between agents. 
Unlike (a), where agents can directly access most objects, or (b), where roles are spatially separated, the counter enforces structured interaction through a shared bottleneck. 
This design tests whether agents can use shared intermediate states effectively, manage asynchronous coordination, and avoid deadlocks or inefficient waiting behaviors.

Across all layouts, agents operate under partial observability and must coordinate through sequential decision-making. 
The environments differ in whether action spaces are shared or role-specialized, and in how coordination dependencies are structured (implicit vs. enforced vs. mediated). 
This diversity enables systematic evaluation of coordination stability, role-conditioned coordination, and failure recovery in long-horizon multi-agent systems.

\appsubsection{Recipe Design and Task Diversity}
To support systematic evaluation of long-horizon coordination, we construct a diverse set of recipes that vary in complexity, dependency structure, and coordination requirements. 
Each recipe defines a sequence of sub-tasks, such as ingredient collection, preparation, cooking, and delivery, with different levels of inter-agent dependency.

We design recipes to capture varying coordination patterns. 
Simple recipes require minimal coordination and can be completed by a single agent, while more complex recipes involve multiple ingredients, intermediate preparation steps, and strict ordering constraints. 
These complex recipes require agents to coordinate temporally extended actions, perform role specialization, and maintain consistent task allocation over multiple steps.

In addition, some recipes introduce shared intermediate objects (e.g., partially prepared ingredients or dishes), requiring agents to coordinate through handoffs and shared workspace usage. 
This enables evaluation of coordination behaviors such as division of labor, dependency handling, and recovery from coordination failures.

\newcolumntype{C}[1]{>{\centering\arraybackslash}p{#1}}
\begin{table}[h]
\centering
\begin{tabular}{C{0.09\columnwidth} C{0.04\columnwidth} m{0.27\columnwidth} m{0.48\columnwidth}}
\toprule
\textbf{Difficulty} & \textbf{Level} & \textbf{Recipe} & \textbf{Procedure} \\
\midrule
\multirow[c]{2}{*}{Easy}
& 1 & \texttt{Baked Mushroom}
& Mushroom $\rightarrow$ Bake $\rightarrow$ Serve \\

& 2 & \texttt{Boiled Onion Slices}
& Onion $\rightarrow$ Slice $\rightarrow$ Boil $\rightarrow$ Serve \\
\midrule

\multirow[c]{2}{*}{Medium}
& 3 & \texttt{Baked Tomato Soup}
& Tomato $\rightarrow$ Slice $\rightarrow$ Bake $\rightarrow$ Cook soup $\rightarrow$ Serve \\

& 4 & \texttt{Sliced Broccoli and Mashed Tofu Stew}
& Slice broccoli + Mash tofu $\rightarrow$ Cook stew $\rightarrow$ Serve \\
\midrule

\multirow[c]{2}{*}{Hard}
& 5 & \texttt{Mashed Sweet Potato and Chickpea Patty}
& Slice sweet potato $\rightarrow$ Boil $\rightarrow$ Mash; Chickpea + mashed sweet potato $\rightarrow$ Bake $\rightarrow$ Serve \\

& 6 & \texttt{Cauliflower, Spinach, and Tomato Patty}
& Slice cauliflower $\rightarrow$ Cook $\rightarrow$ Mash; Slice tomato $\rightarrow$ Bake with spinach $\rightarrow$ Serve \\
\bottomrule
\end{tabular}
\caption{Representative recipes across difficulty levels in LLM-Overcooked. Higher-level recipes require longer dependency chains and more coordinated preparation.}
\label{appendix:table:recipe_examples}
\end{table}

To illustrate the increasing task complexity, Table~\ref{appendix:table:recipe_examples} shows representative recipes from all six difficulty levels. 
Lower-level recipes involve a single ingredient and a short preparation sequence, while higher-level recipes introduce additional ingredients, intermediate objects, and longer dependency chains. 
As the level increases, agents must coordinate across more structured preparation steps, handoffs, and final composition, making the tasks progressively more demanding for long-horizon coordination.

\begin{tcolorbox}[
  title={Example: Level-6 Recipe.},
  colback=white,
  colframe=black,
  boxrule=0.6pt,
  arc=2pt,
  left=6pt,right=6pt,top=4pt,bottom=4pt
]
\textbf{TASK NAME:}

\texttt{Cauliflower Spinach and Tomato Patty}

\textbf{INGREDIENTS:}

Cauliflower(1)

Spinach(1)

Tomato(1)

\textbf{COOKING STEPS:}

1. Cut the cauliflower into slices.

2. Place the cauliflower slices in a pot and cook for 3 timesteps.

3. Transfer the boiled cauliflower slices to a blender and stir for 3 timesteps.

4. Cut the tomato into slices.

5. Place the spinach, mashed cauliflower, and tomato slices in the oven and bake for 3 timesteps.

6. Transfer the patty to a dish and serve.
\end{tcolorbox}

We additionally provide a representative recipe specification to illustrate how task goals, ingredients, and cooking dependencies are defined in LLM-Overcooked.

\appsubsection{Training and Evaluation Environments}

To evaluate DriCo in long-horizon coordination, LLM-Overcooked provides separate training and evaluation recipe sets across multiple coordination layouts. 
In the main protocol, training and evaluation use disjoint recipe sets, thereby evaluating in-layout generalization to unseen recipe compositions.

\begin{table}[h]
\centering
\begin{tabular}{l c l}
\toprule
\textbf{Split} & \textbf{\# Recipes} & \textbf{Description} \\
\midrule
Training & $80$ & Diverse recipes across complexity levels \\
Test & $30$ & Held-out recipes with unseen ingredient combinations \\
\bottomrule
\end{tabular}
\caption{Recipe splits for training and evaluation in LLM-Overcooked.}
\label{appendix:table:recipe_split}
\end{table}

As summarized in Table~\ref{appendix:table:recipe_split}, LLM-Overcooked contains $80$ training recipes and $30$ test recipes.
The training recipes span varying complexity levels and ingredient combinations, while the test recipes are not used during training.
This split prevents agents from relying on memorized recipe-specific strategies. 
Instead, agents must learn general coordination behaviors that transfer across ingredient combinations, dependency structures, and task lengths. 
In the main in-layout protocol, because the layouts are shared across training and evaluation, performance differences more directly reflect whether agents can generalize coordination policies to unseen recipes rather than to unseen map geometries.

\appsubsection{Benchmark Comparison}
\label{appendix:benchmark_comparison}

LLM-Overcooked is designed as an LLM-oriented extension of Overcooked-AI~\cite{carroll2019utility} for studying long-horizon multi-agent coordination. 
Table~\ref{tab:benchmark_comparison} summarizes the main differences between Overcooked-AI~\cite{carroll2019utility}, Collab-Overcooked~\cite{sun-etal-2025-collab}, and the proposed LLM-Overcooked benchmark.

\begin{table*}[h]
\centering
\renewcommand{\arraystretch}{1.15}
\setlength{\tabcolsep}{5pt}
\begin{tabular}{lccc}
\toprule
\textbf{Benchmark Feature}
& \textbf{Overcooked-AI~\cite{carroll2019utility}}
& \textbf{Collab-Overcooked~\cite{sun-etal-2025-collab}}
& \textbf{\makecell[c]{LLM-Overcooked\\(Proposed)}}\\
\midrule

\makecell[l]{Grid-based\\cooperative cooking}
& \cmark & \cmark & \cmark \\
\midrule
\makecell[l]{Multiple coordination\\layouts}
& \cmark & \cmark & \cmark \\
\midrule
\makecell[l]{LLM-oriented\\language interface}
& \xmark & \cmark & \cmark \\
\midrule
\makecell[l]{Structured recipe\\compositions}
& \xmark & \xmark & \cmark \\
\midrule
\makecell[l]{Disjoint train--test\\recipe sets}
& \xmark & \xmark & \cmark \\
\midrule
\makecell[l]{Reference trajectory\\datasets}
& \xmark & \xmark & \cmark \\
\bottomrule
\end{tabular}
\caption{
Comparison between Overcooked-AI, Collab-Overcooked, and the proposed LLM-Overcooked benchmark.
Check marks indicate that the benchmark explicitly supports the corresponding feature.
}
\label{tab:benchmark_comparison}
\end{table*}

As shown in Table~\ref{tab:benchmark_comparison}, LLM-Overcooked retains the cooperative cooking structure of Overcooked-AI while adapting it to LLM-based multi-agent coordination. Compared with Collab-Overcooked, it adds structured recipes, disjoint train--evaluation configurations, held-out recipe compositions, and reference trajectory datasets, enabling controlled evaluation of long-horizon coordination generalization.

\newpage
\appsection{Dataset Construction}\label{appendix:data}
We construct module-specific datasets from trajectories collected in LLM-Overcooked.
Each trajectory is first parsed into timestep-level records containing the environment state, agent identity, recipe information, current sub-goals, executed actions, and transition outcomes. 
From these records, we derive training instances for the three modules in our framework: \texttt{Coordinator}, \texttt{Planner}, and \texttt{Actor}. 
The examples below show the resulting dataset formats using a \texttt{baked\_eggplant} trajectory, with intermediate timesteps omitted for readability.

\begin{tcolorbox}[
  title={\texttt{Coordinator} Dataset Format},
  colback=white,
  colframe=black,
  boxrule=0.6pt,
  arc=2pt,
  left=6pt,right=6pt,top=4pt,bottom=4pt
]
\begin{verbatim}
{
  "Task": "Baked_eggplant.",
  "Role Assignment": {
    "Chef": ["oven0", "pot0", "delivery"],
    "Assistant": ["blender0", "chopping_board0", "ingredient_dispenser", 
    "dish_dispenser"]
  },
  "Coordinator Samples": [
    {
      "t": 0,
      "Chef space": pot0  oven0  counter
      "Assistant space": chopping_board0  blender0  dish_dispenser  
      ingredient_dispenser
      "Subgoal_started_at": scene 0. 
      "Kitchen_text": 
      {
          "<Chef> holds nothing; <Assistant> holds nothing; <pot0> is 
          empty; <chopping_board0> is empty; <oven0> is empty; <blender0> 
          is empty; 3 counters can be visited by <Chef>. Their states 
          are as follows: counters have nothing.\n"  },
      "Shared_context": 
      {
          "The team is preparing an order of baked_eggplant.\n Right 
          now, Chef has not started any subgoal yet, while Assistant has 
          not started any subgoal yet.\n Role assignment: Chef handles 
          oven0, pot0, and delivery; Assistant handles blender0, 
          chopping_board0, ingredient_dispenser, and dish_dispenser.\n 
          COOKING STEPS:\n 1. Pick up an eggplant.\n 2. Place the eggplant 
          in the oven and bake for 3 timesteps.\n 3. Take the baked 
          eggplant out of the oven and serve it."  },
    },
    "...",
    {
      "t": 15,
      "Shared_context": 
      {
          "The team is preparing an order of baked_eggplant.\n Right 
          now, Chef is working to pick up baked_eggplant from oven0 
          and deliver it, while Assistant is waiting until the dish is 
          delivered.\nCOOKING STEPS:\n1. Pick up an eggplant.\n 2. Place 
          the eggplant in the oven and bake for 3 timesteps.\n 3. Take 
          the baked eggplant out of the oven and serve it."  },
    }
  ]
}
\end{verbatim}
\end{tcolorbox}
The \texttt{Coordinator} dataset trains \texttt{Coordinator} to generate a shared context.

\begin{tcolorbox}[
  title={\texttt{Planner} Dataset Format},
  colback=white,
  colframe=black,
  boxrule=0.6pt,
  arc=2pt,
  left=6pt,right=6pt,top=4pt,bottom=4pt
]
\begin{verbatim}
{
  "Task": "Baked_eggplant.",
  "Role Assignment": {
    "Chef": ["oven0", "pot0", "delivery"],
  },
  "Planner Samples": [
    {
      "t": 0,
      "State": 
          "Chef holds nothing; Assistant holds nothing; oven0 and
          counters are empty.",
      "Shared Context": 
          "The team is preparing baked_eggplant. Both
          agents have not started yet. Chef handles oven0, pot0, and 
          delivery, while Assistant handles ingredient_dispenser and 
          dish_dispenser.",
      "Recipe": [
          "pick up eggplant",
          "bake eggplant in oven0",
          "serve baked_eggplant"  
       ],
      "Sub-goal": "Wait for Assistant to place the next required item 
      on the counter.",
    },
    "...",
    {
      "t": 14,
      "State": 
          "Chef holds nothing; Assistant holds nothing; oven0 has
          baked_eggplant.",
      "Shared Context": 
          "Chef is waiting for oven0 to finish baking,
          while Assistant is waiting until the dish is delivered.",
      "Recipe Progress": "eggplant has been baked; delivery remains",
      "Sub-goal": "Pick up baked_eggplant from oven0 and deliver it.",
    }
  ]
}
\end{verbatim}
\end{tcolorbox}
The \texttt{Planner} dataset, $\mathcal{D}_{\mathrm{plan}}$, trains each role-conditioned \texttt{Planner} to predict the next high-level sub-goal from the current state, recipe information, and coordinator-generated shared context. 

\begin{tcolorbox}[
  title={\texttt{Actor} Dataset Format},
  colback=white,
  colframe=black,
  boxrule=0.6pt,
  arc=2pt,
  left=6pt,right=6pt,top=4pt,bottom=4pt
]
\small
\begin{verbatim}
{
  "Task": "Baked_eggplant.",
  "Recipe": [
    "pick up eggplant",
    "bake eggplant in oven0",
    "serve baked_eggplant"
  ],
  "Actor Samples": [
    {
      "t": 0,
      "State": "Chef holds nothing; Assistant holds nothing; oven0 and counters 
      are empty.",
      "Sub-goal": "Wait for Assistant to place the next required item on the
      counter.",
      "Action": "wait(1)",
      "Done": false,
      "Next State": "Chef holds nothing; Assistant holds nothing; oven0 and 
      counters remain empty.",
      "Next Sub-goal": "Wait for Assistant to place the next required item on 
      the counter."
    },
    "...",
    {
      "t": 14,
      "State": "Chef holds nothing; Assistant holds nothing; oven0 has
      baked_eggplant.",
      "Sub-goal": "Pick up baked_eggplant from oven0 and deliver it.",
      "Action": "pickup(baked_eggplant, oven0)",
      "Done": false,
      "Next State": "Chef holds a dish with baked_eggplant; oven0 is empty.",
      "Next Sub-goal": "Pick up baked_eggplant from oven0 and deliver it."
    },
    {
      "t": 15,
      "Agent": "Chef",
      "State": "Chef holds a dish with baked_eggplant; Assistant holds 
      nothing.",
      "Sub-goal": "Pick up baked_eggplant from oven0 and deliver it.",
      "Action": "deliver_soup()",
      "Done": true,
      "Next State": "Chef holds nothing; Assistant holds nothing; the order 
      is delivered.",
      "Next Sub-goal": ""
    }
  ]
}
\end{verbatim}
\end{tcolorbox}
The trajectory records form the transition dataset
$\mathcal{D}_{\mathrm{act}}$ for critic learning.

In summary, our dataset construction pipeline decomposes each multi-agent trajectory into three levels of supervision. This hierarchical decomposition enables the framework to learn coordination, planning, and action execution from the same underlying trajectory data.

\newpage
\appsection{Model Structure}\label{appendix:model_structure}
\appsubsection{Low-Rank Adaptation}
We adopt low-rank adaptation (LoRA)~\cite{hu2022lora} for parameter-efficient fine-tuning of DriCo.  \texttt{Coordinator}, \texttt{Planner}, and \texttt{Actor} share the same pretrained backbone and maintain separate LoRA adapters for their distinct
functions.
\texttt{Coordinator} adapter is optimized for shared context construction and drift-aware intervention; \texttt{Planner} adapter is optimized for generating role- and context-conditioned sub-goals; and \texttt{Actor} adapter is optimized for sub-goal-conditioned low-level action execution. 
During training and inference, only the adapter corresponding to the active module is enabled, allowing modular specialization without updating the full backbone.

\appsubsection{Input-Output Examples}
We provide representative input-output examples for the two coordination functions of \texttt{Coordinator}. We illustrate how \texttt{Coordinator} constructs a shared context from recipe information, current sub-goals, and the environment state. This example shows only the active redundancy component.

\begin{tcolorbox}[
  title={Input / Output Example: \texttt{Coordinator} Shared-Context Construction},
  colback=cyan!5,
  colframe=gray,
  coltitle=white,
  fonttitle=\bfseries,
  boxrule=0.6pt,
  arc=2pt,
  left=6pt,right=6pt,top=4pt,bottom=4pt
]
\textbf{Task:} Build a shared context by summarizing the recipe and each agent's sub-goal.

\textbf{Input:}

You are the coordinator. Build a shared context by summarizing the recipe and each agent's sub-goal. \\

\textbf{- Recipe:} Tomato Soup requires tomato. Steps: get tomato, cook tomato in pot0, fill dish, deliver. \\

\textbf{- Chef's sub-goal:} Cook tomato in pot0. \\

\textbf{- Assistant's sub-goal:} Pick up tomato from ingredient dispenser and place it on the counter. \\

\textbf{- State:} \\
Chef space: pot0 oven0 serving\_area counter. \\
Assistant space: ingredient\_dispenser dish\_dispenser chopping\_board blender0 counter. \\
Chef holds nothing. \\
Assistant holds nothing. \\
pot0 is empty. \\
counter is empty. \\

\textbf{Instruction:} Write ONE concise paragraph with the following structure:
\begin{itemize}
    \item Start with: ``The team is preparing an order of \textless dish\textgreater.''
    \item Then describe current progress: ``Right now, Chef \textless chef\_status\textgreater, while Assistant \textless assistant\_status\textgreater.''
    \item If a sub-goal is ``(not started)'', phrase it as ``has not started any sub-goal yet''.
    \item If either sub-goal is ``(not started)'', append the role assignment.
    \item End with a numbered summary of the recipe steps.
\end{itemize}

\textbf{Output:}

The team is preparing an order of Tomato Soup. Right now, Chef is working to cook tomato in pot0, while Assistant is working to pick up tomato from the ingredient dispenser and place it on the counter. 1. Get tomato. 2. Cook tomato in pot0. 3. Fill dish. 4. Deliver.
\end{tcolorbox}

\newpage
The second example illustrates the critique mode, where \texttt{Coordinator} evaluates an agent's proposed sub-goal, detects coordination drift, and provides corrective feedback when the sub-goal is inappropriate.

\begin{tcolorbox}[
  title={Input / Output Example: \texttt{Coordinator} Intervention},
  colback=orange!7,
  colframe=gray,
  coltitle=white,
  fonttitle=\bfseries,
  boxrule=0.6pt,
  arc=2pt,
  left=6pt,right=6pt,top=4pt,bottom=4pt
]
\textbf{Task:} Evaluate whether an agent's proposed sub-goal is appropriate for cooperative cooking.

\textbf{Input:}

You are the Coordinator. Evaluate whether Chef's proposed sub-goal is appropriate for cooperative cooking. \\

\textbf{\# Recipe} \\
Tomato Soup requires tomato. \\
Steps: get tomato, cook tomato in pot0, fill dish, deliver. \\

\textbf{\# Current State} \\
Chef space: pot0 oven0 serving\_area counter. \\
Assistant space: ingredient\_dispenser dish\_dispenser chopping\_board blender0 counter. \\
Chef holds nothing. \\
Assistant holds nothing. \\
Counter has tomato. \\
pot0 is empty. \\

\textbf{\# Roles} \\
Chef handles: pot0, oven0, serving\_area, counter. \\
Assistant handles: ingredient\_dispenser, dish\_dispenser, chopping\_board, blender0, counter. \\

\textbf{\# Sub-goal Under Review} \\
Chef's sub-goal: ``Pick up the tomato from the counter and put it into pot0.'' \\
(Assistant's sub-goal: ``Pick up the tomato from the counter and put it into pot0.'') \\

\textbf{\# Decision Criteria} \\
- Approve if the sub-goal aligns with the current state and recipe progress. \\
- Reject if there is a drift. Drift types: \\
\quad * loop: Both agents are waiting for each other. Waiting for an active utensil or for a teammate who has not started is NOT a loop. \\
\quad * redundancy: Both agents are attempting the EXACT same action with the same source, same object, and same target. \\
\quad * conflict: The sub-goal conflicts with the current state, such as a missing prerequisite, role violation, or competing for the same target. \\

\textbf{\# Output Format} \\
If appropriate, respond with: \\
Appropriate sub-goal. \\
\textless one sentence explaining why\textgreater \\

If inappropriate, respond with: \\
Drift: \textless loop$|$redundancy$|$conflict\textgreater \\
Feedback: \textless one or two sentences citing the state, the issue, and what Chef should do instead\textgreater \\

\textbf{Output:}

Drift: redundancy \\
Feedback: Chef and Assistant are attempting the exact same tomato pickup sub-goal from the counter to pot0, but only one agent needs to perform this action. Since Chef can access pot0, Chef should proceed with the pot-side step only after one agent is assigned to handle the tomato pickup.
\end{tcolorbox}

\newpage
We also provide examples of \texttt{Planner} and \texttt{Actor} to illustrate hierarchical decision-making.

\begin{tcolorbox}[
  title={Input / Output Example 1: \texttt{Planner}},
  colback=white,
  colframe=black,
  boxrule=0.6pt,
  arc=2pt,
  left=6pt,right=6pt,top=4pt,bottom=4pt
]
\textbf{Task:} Generate one sub-goal for the Chef.

\textbf{Input:}

You are Chef in LLM-Overcooked. \\

Output exactly one sub-goal sentence. \\

Chef can access: pot, oven, counter, serving area. \\
Chef CANNOT access: ingredient\_dispenser, dish\_dispenser, chopping\_board, blender. \\

\textbf{- Shared context:} \\

The team is preparing an order of Tomato Soup. Right now, Chef is waiting to cook tomato in pot0, while Assistant is responsible for fetching tomato and placing it on the counter. 1. Get tomato. 2. Cook tomato in pot0. 3. Fill dish. 4. Deliver. \\

\textbf{- Current state:} 

Chef space: pot0 oven0 serving\_area counter. \\
Assistant space: ingredient\_dispenser dish\_dispenser chopping\_board blender0 counter. \\
counter has tomato. pot0 is empty. Chef holds nothing. \\

sub-goal: \\

\textbf{Output:}

Pick up the tomato from the counter and put it into pot0.
\end{tcolorbox}

\begin{tcolorbox}[
  title={Input / Output Example 2: \texttt{Planner}},
  colback=white,
  colframe=black,
  boxrule=0.6pt,
  arc=2pt,
  left=6pt,right=6pt,top=4pt,bottom=4pt
]
\textbf{Task:} Generate one sub-goal for the Assistant.

\textbf{Input:}

You are Assistant in LLM-Overcooked. \\

Output exactly one sub-goal sentence. \\

Assistant can access: chopping\_board, blender, ingredient\_dispenser, dish\_dispenser, counter. \\
Assistant CANNOT access: pot, oven, serving area. \\

\textbf{- Shared context:} \\

The team is preparing an order of Tomato Soup. Right now, Chef is waiting for tomato at pot0, while Assistant is responsible for fetching tomato and placing it on the counter. 1. Get tomato. 2. Cook tomato in pot0. 3. Fill dish. 4. Deliver. \\

\textbf{- Current state: }

Chef space: pot0 oven0 serving\_area counter. \\
Assistant space: ingredient\_dispenser dish\_dispenser chopping\_board blender0 counter. \\
counter is empty. pot0 is empty. \\
Assistant holds nothing. \\

sub-goal: \\

\textbf{Output:}

Pick up a tomato from the ingredient dispenser and place it on the counter.
\end{tcolorbox}

\begin{tcolorbox}[
  title={Input / Output Example: \texttt{Actor}},
  colback=white,
  colframe=black,
  boxrule=0.6pt,
  arc=2pt,
  left=6pt,right=6pt,top=4pt,bottom=4pt
]
\textbf{Task:} Convert a sub-goal into one executable action.

\textbf{Input:}

You are Chef in LLM-Overcooked. \\

Given the sub-goal and current state, output exactly ONE executable action and one completion flag. Output ONLY the two lines below, in this exact format. No explanation, no extra lines. \\

Valid action functions: pickup(item, utensil), place\_obj\_on\_counter(), put\_obj\_in\_utensil(utensil), cook(utensil), $\cdots$. \\

\textbf{=== SUB-GOAL ===} \\
Pick up the tomato from the counter and put it into pot0. \\

\textbf{=== CURRENT STATE ===} \\
Chef is at the counter. counter has tomato. pot0 is empty. Chef is holding nothing. \\

\textbf{=== OUTPUT FORMAT ===} \\
action: \textless one valid action\textgreater \\
done: \textless true$|$false\textgreater \\

\textbf{Output:}

action: pickup(tomato, counter) \\
done: false

\textbf{Next Input:} \\

\textbf{=== SUB-GOAL ===} \\
Pick up the tomato from the counter and put it into pot0. \\

\textbf{=== CURRENT STATE ===} \\
Chef is at pot0. Chef is holding tomato. pot0 is empty. \\

\textbf{Output:}

action: put\_obj\_in\_utensil(pot0) \\
done: true
\end{tcolorbox}

\appsubsection{Hyperparameters}\label{appendix:hyperparameter}
\begin{table}[H]
    \centering
    \renewcommand{\arraystretch}{1.15}

    \begin{tabular}{p{0.45\linewidth} c c c}
        \toprule
        \textbf{Hyperparameter} 
        & \textbf{Coordinator} 
        & \textbf{Planner} 
        & \textbf{Actor} \\
        & \textbf{Preference Opt.} 
        & \textbf{SFT} 
        & \textbf{Preference Opt.} \\
        \midrule

        \rowcolor{gray!12}\multicolumn{4}{c}{\textit{Backbone / Adaptation}}\\
        LoRA rank $r$ & $32$ & $32$ & $16$ \\
        LoRA $\alpha_{\mathrm{LoRA}}$ & $64$ & $64$ & $32$ \\
        LoRA dropout & $0.05$ & $0.05$ & $0.05$ \\

        \midrule
        \rowcolor{gray!12}\multicolumn{4}{c}{\textit{Generation / Decoding}}\\
        Max new tokens & $128$ & $32$ & $8$ \\
        Temperature & $0.7$ & $0.7$ & $0.7$ \\
        Top-$p$ & $0.9$ & $0.9$ & $0.9$ \\

        \midrule
        \rowcolor{gray!12}\multicolumn{4}{c}{\textit{Optimization}}\\
        Optimizer & AdamW & AdamW & AdamW \\
        Batch size & $8$ & $8$ & $8$ \\
        Training epochs & $3$ & $3$ & $3$ \\
        Learning rate & $1\times10^{-5}$ & $1\times10^{-5}$ & $1\times10^{-5}$ \\
        Critic learning rate & -- & -- & $1\times10^{-5}$ \\
        Discount factor $\gamma$ & -- & -- & $0.99$ \\

        \midrule
        \rowcolor{gray!12}\multicolumn{4}{c}{\textit{Preference Optimization}}\\
        Preference scaling factor $\beta$ & $0.5$ & -- & $0.5$ \\
        Clipping value & $5$ & -- & -- \\
        Reference policy 
        & $\pi^{\mathrm{ref}}_{\theta_{\mathrm{crd}}}$ 
        & -- 
        & $\pi^{\mathrm{ref}}_{\theta_i}$ \\

        \midrule
        \rowcolor{gray!12}\multicolumn{4}{c}{\textit{Coordinator / Drift Control}}\\
        Drift weights $(\lambda_c,\lambda_r,\lambda_l)$ & $(1.0, 1.0, 1.0)$ & -- & -- \\
        Trigger-drift threshold $\delta$ & $0$ & -- & -- \\
        Planning-drift threshold $\delta_{\mathrm{plan}}$ & $0$ & -- & -- \\
        Maximum revision steps $K$ & $3$ & -- & -- \\
        Loop detection window & $29$ & -- & -- \\

        \midrule
        \rowcolor{gray!12}\multicolumn{4}{c}{\textit{Actor Value Learning / Preference Construction}}\\
        Actor candidates $M_{\mathrm{cand}}$ & -- & -- & $4$ \\
        Target critic update coefficient $\tau_Q$ & -- & -- & $0.005$ \\

        \midrule
        \rowcolor{gray!12}\multicolumn{4}{c}{\textit{Evaluation}}\\
        Evaluation episodes $M$ & \multicolumn{3}{c}{$30$} \\
        Random seeds & \multicolumn{3}{c}{$3$} \\
        Maximum episode horizon $T$ & \multicolumn{3}{c}{$120$} \\

        \bottomrule
    \end{tabular}
     \caption{Hyperparameter configurations for \texttt{Coordinator}, \texttt{Planner}, and \texttt{Actor} training.}
    \label{tab:hyperparams_drico}
\end{table}

\newpage
\appsection{Metrics}\label{appendix:metric}
We evaluate task performance using SR and PC. 
For each episode $e$, success is defined as whether the agents complete and deliver the target recipe within the maximum episode horizon. 
Given $M$ evaluation episodes, the SR is
\[
\mathrm{SuccessRate}
=
\frac{1}{M}
\sum_{e=1}^{M}
\mathds{1}\left[\mathrm{Success}(e)\right].
\]
To capture partial progress in long-horizon tasks, we additionally compute PC based on recipe-specific milestones. 
For each recipe $r$, let $\mathcal{K}_r$ denote the ordered set of required milestones, including ingredient acquisition, station placement, cooking or processing, dish filling, and delivery. 
For an episode $e$ with recipe $r(e)$, PC is defined as
\[
\mathrm{Progress}(e)
=
\frac{1}{|\mathcal{K}_{r(e)}|}
\sum_{k \in \mathcal{K}_{r(e)}}
\mathds{1}\left[k \text{ is completed in } e\right],
\quad
\mathrm{PC}
=
\frac{1}{M}
\sum_{e=1}^{M}
\mathrm{Progress}(e).
\]
PC is included because long-horizon tasks may fail near completion despite substantial intermediate progress, which the SR alone cannot capture.

\appsection{Baselines}\label{appendix:baseline}
All baselines are instantiated with the same backbone LLMs used by DriCo, while preserving their original method-specific coordination mechanisms. The backbone LLM is standardized only to control for base-model capability, not to simplify or remove baseline functionality.
All methods are evaluated through the same simulation wrapper. We keep the environment interface, observation format, action parser, valid-action constraints, decoding hyperparameters, episode horizon, and evaluation protocol fixed across methods whenever applicable. 

Thus, the comparison controls for the LLM backbone and environment interface while allowing each method to use its own native coordination design. This setup is intended to evaluate differences in coordination strategy rather than differences in model scale, prompting infrastructure, or simulator access.

\paragraph{Prompting- and Reasoning-Based Coordination.}
These baselines coordinate agents primarily through prompting, dialogue, in-context reasoning, or replanning. While they can adapt coordination decisions online, they do not explicitly learn a team-level coordination policy from coordination failures. In contrast, DriCo models conflict, redundancy, and repetitive loops as coordination drift and uses drift-derived preferences to optimize shared coordination contexts and trigger selective intervention.

\begin{itemize}[leftmargin=*, topsep=0pt, itemsep=0pt]
    \item \texttt{RoCo}~\cite{10610855}: RoCo is a dialogue-based multi-robot collaboration framework in which LLM agents exchange observations, jointly generate sub-task plans, and refine them using centralized environment feedback such as task constraints, inverse-kinematics feasibility, and collision checking. It is therefore our closest baseline in terms of explicit joint planning. However, RoCo resolves coordination issues through iterative dialogue and replanning based on feasibility feedback, whereas DriCo learns which shared coordination contexts lead to lower coordination drift and intervenes selectively when drift emerges.

    \item \texttt{ProAgent}~\cite{10.1609/aaai.v38i16.29710}: ProAgent is an LLM-based cooperative agent for Overcooked-AI that infers teammate intentions from language-converted states and adapts its own high-level skill accordingly. Its coordination is driven by agent-level reasoning, including planning, verification, memory, control, and belief correction. In contrast, DriCo explicitly optimizes team-level coordination by learning from drift in the jointly induced sub-goals rather than relying only on online reasoning about teammate behavior.

    \item \texttt{Collab-Overcooked}~\cite{sun-etal-2025-collab}: Collab-Overcooked is instantiated as an in-context learning baseline using the agent prompts provided by the original framework for natural-language multi-agent coordination. Its prompts induce responsibility allocation, communication, and task-state-aware action selection without updating model parameters. DriCo instead uses observed coordination drift as a learning signal, allowing the coordination policy to distinguish shared contexts that induce effective cooperation from those that lead to conflict, redundant actions, or repetitive loops.
\end{itemize}

\paragraph{Modular Coordination.}
Unlike prompting-based methods, modular coordination approaches explicitly structure cooperation through specialized components for perception, memory, communication, planning, and execution. However, the modular decomposition itself does not provide an explicit objective for identifying or reducing coordination drift. DriCo instead directly uses drift-related coordination outcomes to optimize how agents form and revise shared coordination contexts.

\begin{itemize}[leftmargin=*, topsep=0pt, itemsep=0pt]
    \item \texttt{CoELA}~\cite{zhang2023building}: CoELA is a modular cooperative embodied language agent integrating perception, memory, communication, planning, and execution for decentralized cooperation under partial observability and costly communication. It provides a strong modular baseline for structured agent interaction. In contrast, DriCo explicitly evaluates the coordination quality induced by shared contexts and uses conflict, redundancy, and loop drift to guide coordination learning and selective intervention.
\end{itemize}


\paragraph{Positioning Relative to Related Directions.}
DriCo is related to dynamic orchestration of LLM agents~\cite{dang2025multiagentcollaborationevolvingorchestration}, long-horizon agent drift analysis~\cite{rath2026agentdriftquantifyingbehavioral}, and multi-agent preference-based reinforcement learning~\cite{10.5555/3709347.3743639}.
These directions address complementary aspects of multi-agent systems, but are not directly transferable to our environment-interacting setting without substantial adaptation. Dynamic orchestration primarily optimizes the routing or sequencing of reasoning agents, whereas DriCo coordinates agents that must generate and execute interdependent sub-goals over evolving environment states.
Agent drift analysis characterizes broad behavioral degradation, whereas DriCo defines coordination-specific drift---conflict, redundancy, and loop---and uses it both to train the shared-context policy and to trigger selective intervention.
Preference-based multi-agent reinforcement learning learns from trajectory-level preference labels over symbolic policies, whereas DriCo constructs preferences over shared contexts according to the coordination quality of the induced language sub-goals.
Accordingly, we treat these methods as related research directions and compare DriCo experimentally against methods that can be instantiated under the same language-conditioned observation, planning, and action interface.

\appsection{Notation}
\label{appendix:notation}

\begin{table}[H]
\centering
\renewcommand{\arraystretch}{1.2}
\begin{tabular}{C{0.08\linewidth}|p{0.35\linewidth}|C{0.08\linewidth}|p{0.35\linewidth}}
\toprule
\textbf{Notation} & \textbf{Description} & \textbf{Notation} & \textbf{Description} \\
\midrule
$\mathcal I$ & set of agents & $i$ & i-th agent\\
$\mathcal{S}$ & state space & $\mathbf s_t$ & environment state at $t$ \\
$\mathcal{A}_i$ & action space of agent $i$ & $a_{t,i}$ & primitive action of agent $i$ at $t$ \\
$\mathcal{A}_{t,i}^{\mathrm{valid}}$ & environment-valid primitive action set for agent $i$ at $t$ & $\mathbf{a}_t$ & joint primitive action at $t$ \\
$\mathcal{O}_i$ & observation space of agent $i$ & $o_{t,i}$ & local observation of agent $i$ at $t$ \\
$\mathbf{o}_t$ & joint observation at $t$ & $\Omega_i$ & observation function of agent $i$ \\
$\mathcal{T}$ & state transition function & $\mathcal{R}$ & reward function \\
$\gamma$ & discount factor & $N$ & number of agents \\
\midrule
$\ell$ & planning step index & $\tau_\ell$ & environment timestep \\
${T}_{\mathrm{plan}}$ & set of planning steps & $g_{\ell,i}$ & candidate sub-goal of agent $i$ at $\ell$ \\
$\mathbf{g}_\ell$ & tuple of candidate sub-goals at $\ell$ & $\rho_i$ & role assigned to agent $i$ \\
$\mathbf{c}_\ell$ & shared context at $\ell$ & $\mathbf{x}_\ell$ & coordination state at $\ell$ \\
$\zeta_{t,i}$ & actor input, e.g., $(o_{t,i},g_{\ell,i})$ & $\mathcal C$ & communication buffer \\
\midrule
$\pi_{\theta_{\mathrm{crd}}}$ & coordinator policy & $\pi_{\theta_{\mathrm{crd}}}^{\mathrm{ref}}$ & reference coordinator policy \\
$\pi_{\psi_i}$ & planner policy of agent $i$ & $\pi_{\theta_i}$ & actor policy of agent $i$ \\
$\pi_{\theta_i}^{\mathrm{ref}}$ & reference actor policy of agent $i$ & $Q_{\omega_i}$ & sub-goal-conditioned action-value function \\
$\bar{Q}_{\omega_i}$ & target action-value function & $\omega_i$ & critic parameters of agent $i$ \\
\bottomrule
\end{tabular}
\caption{Basic Environment and Hierarchical Decision Notation}
\end{table}

\begin{table}[H]
\centering
\renewcommand{\arraystretch}{1.2}
\begin{tabular}{C{0.08\linewidth}|p{0.34\linewidth}|C{0.09\linewidth}|p{0.35\linewidth}}
\toprule
\textbf{Notation} & \textbf{Description} & \textbf{Notation} & \textbf{Description} \\
\midrule
$d_{\ell}^{\mathrm{conf}}$ & conflict drift at $\ell$ & $d_{\ell}^{\mathrm{red}}$ & redundancy drift at $\ell$ \\
$d_{\ell}^{\mathrm{loop}}$ & loop drift at $\ell$ & $D_{\ell}^{\mathrm{trig}}$ & trigger drift for intervention \\
$D_{\ell}^{\mathrm{plan}}$ & planning drift for within-step revision & $\lambda_c,\lambda_r,\lambda_l$ & drift weighting coefficients \\
$\delta$ & intervention threshold for trigger drift & $\delta_{\mathrm{plan}}$ & revision threshold for planning drift \\
$k$ & loop detection window size & $K$ & maximum number of revision steps \\
$\kappa(\cdot)$ & sub-goal normalization function & $\phi_g$ & pairwise sub-goal incompatibility function \\
$\phi_r$ & indicator of unnecessary duplicate work &
$\mathrm{Loop}(\cdot)$ & loop detection predicate \\
 $\Xi_{\mathrm{conf}}$ & predefined conflict rule set &
$\chi$ & individual conflict rule \\
$\mathcal{M}_\ell$ & active drift types at planning step $\ell$ &
$\mathcal{I}^{\mathrm{aff}}_\ell$ & affected agents at $\ell$ \\
\bottomrule
\end{tabular}
\caption{Coordination Drift and Intervention Notation}
\end{table}

\begin{table}[H]
\centering
\renewcommand{\arraystretch}{1.2}
\begin{tabular}{C{0.08\linewidth}|p{0.35\linewidth}|C{0.08\linewidth}|p{0.35\linewidth}}
\toprule
\textbf{Notation} & \textbf{Description} & \textbf{Notation} & \textbf{Description} \\
\midrule
$r_{t,i}^{\mathrm{agent}}$ & agent-specific reward for actor training &
$\beta$ & preference scaling factor \\ $s(\mathbf{c}_\ell)$ & coordination score of shared context $\mathbf{c}_\ell$ &
$H$ & number of Coordinator invocations per episode \\
$\mathcal{D}_{\mathrm{crd}}$ & coordinator preference dataset &
$\mathcal{D}_{\mathrm{plan}}$ & planner SFT dataset \\
$\mathcal{D}_{\mathrm{act}}$ & actor transition dataset &
$\mathcal{D}_{\mathrm{act}}^\mathrm{pref}$ & actor preference dataset \\
\midrule
$\mathcal{B}^{\mathrm{crd}}_\ell$ & candidate shared-context set & $M_{\mathrm{crd}}$ & number of coordinator context candidates \\
$\mathbf{c}^w_\ell$ & preferred shared context & $\mathbf{c}^l_\ell$ & less-preferred shared context \\
$\mathcal{B}_{t,i}$ & sampled actor candidate outputs for preference construction & $M_{\mathrm{cand}}$ & number of sampled actor candidate outputs \\
$a^w_{t,i}$ & preferred actor output for agent $i$ & $a^l_{t,i}$ & less-preferred actor output for agent $i$ \\
\midrule
$\mathcal{J}^{\mathrm{crd}}$ & coordinator objective & $\mathcal{J}^{\mathrm{act}}_i$ & actor objective of agent $i$ \\
$\mathcal{L}_{\mathrm{crd}}$ & coordinator loss & $\mathcal{L}_{\mathrm{plan}}$ & planner SFT loss \\
$\mathcal{L}_{\mathrm{act}}$ & actor preference loss & $\mathcal{L}_{Q}$ & critic Bellman regression loss \\
$\tau_Q$ & target critic update coefficient & -- & -- \\
\midrule
$K_{\mathrm{disc}}$ & maximum pairwise message size & $K_{\mathrm{up}}$ & maximum agent-to-coordinator message size \\
$K_{\mathrm{coor}}$ & maximum coordinator-to-agent message size & $C_{\mathrm{disc}}$ & dense pairwise discussion communication cost \\
$C_{\mathrm{coor}}$ & coordinator-mediated communication cost & -- & -- \\
\bottomrule
\end{tabular}
\caption{Training, Preference, and Communication Notation}
\end{table}

\newpage
\appsection{Additional Results}
\label{appendix:additional_results}

\appsubsection{Additional Experiments and Analyses}
\label{appendix:additional_model_performance}

This section provides additional evaluation results for the proposed DriCo. These results complement the main experiments by further illustrating the model's coordination performance across additional layouts and component configurations, including full baseline comparisons on the \texttt{Forced Coordination} and \texttt{Counter Circuit} layouts with both backbone models.

\paragraph{Full Results on Forced Coordination and Counter Circuit.}
We further report the full baseline comparison on the \texttt{Forced Coordination} and \texttt{Counter Circuit} layouts. \texttt{Forced Coordination} requires strong role specialization and explicit inter-agent handoffs, whereas in \texttt{Counter Circuit} ingredients and intermediate items must be exchanged through a shared central counter, so agents coordinate indirectly through a spatial bottleneck. Together, they provide a complementary evaluation of coordination under structured dependencies.

\begin{table*}[h]
\centering
\small
\begin{tabular}{lll|cccccc|c}
\toprule
\textbf{Layout} & \textbf{Backbone} & \textbf{Method}
& \textbf{L1} & \textbf{L2} & \textbf{L3} & \textbf{L4}
& \textbf{L5} & \textbf{L6} & \textbf{Avg.} \\
\midrule

\multirow{10}{*}{\rotatebox[origin=c]{90}{\texttt{Cramped Room}}}
& \multirow{5}{*}{Qwen-2.5 7B}
& RoCo~\cite{10610855}
& $20|43$ & $0|62$ & $0|37$ & $0|31$ & $0|26$ & $0|14$ & $3|36$ \\
& & ProAgent~\cite{10.1609/aaai.v38i16.29710}
& $17|77$ & $17|45$ & $0|29$ & $0|25$ & $0|17$ & $0|23$ & $6|36$ \\
& & Collab-Overcooked~\cite{sun-etal-2025-collab}
& $60|87$ & $0|31$ & $0|19$ & $0|32$ & $0|28$ & $0|18$ & $10|36$ \\
& & CoELA~\cite{zhang2023building}
& $40|95$ & $0|47$ & $0|23$ & $0|28$ & $0|13$ & $0|13$ & $7|37$ \\
\cmidrule(lr){3-10}
& & \textbf{DriCo (Proposed)}
& \cellcolor{LightCyan}$\mathbf{80|91}$
& \cellcolor{LightCyan}$\mathbf{93|95}$
& \cellcolor{LightCyan}$\mathbf{40|61}$
& \cellcolor{LightCyan}$\mathbf{46|62}$
& \cellcolor{LightCyan}$\mathbf{7|36}$
& \cellcolor{LightCyan}$\mathbf{0|24}$
& \cellcolor{LightCyan}$\mathbf{44|62}$ \\
\cmidrule(lr){2-10}

& \multirow{5}{*}{Llama-3.1 8B}
& RoCo~\cite{10610855}
& $20|80$ & $0|47$ & $0|50$ & $0|47$
& \cellcolor{LightCyan}$0|36$
& $0|24$ & $3|47$ \\
& & ProAgent~\cite{10.1609/aaai.v38i16.29710}
& $17|81$ & $0|51$ & $0|50$ & $0|47$ & $0|23$ & $0|21$ & $3|46$ \\
& & Collab-Overcooked~\cite{sun-etal-2025-collab}
& $0|91$ & $0|25$ & $0|36$ & $0|34$ & $0|11$ & $0|20$ & $0|36$ \\
& & CoELA~\cite{zhang2023building}
& $0|75$
& \cellcolor{LightCyan}$20|71$
& $0|45$ & $0|36$ & $0|35$ & $0|19$ & $3|47$ \\
\cmidrule(lr){3-10}
& & \textbf{DriCo (Proposed)}
& \cellcolor{LightCyan}$\mathbf{73|82}$
& $10|43$
& \cellcolor{LightCyan}$\mathbf{50|62}$
& \cellcolor{LightCyan}$\mathbf{70|77}$
& $0|24$
& \cellcolor{LightCyan}$\mathbf{0|33}$
& \cellcolor{LightCyan}$\mathbf{34|54}$ \\

\midrule

\multirow{10}{*}{\rotatebox[origin=c]{90}{\texttt{Forced Coordination}}}
& \multirow{5}{*}{Qwen-2.5 7B}
& RoCo~\cite{10610855}
& $53|96$ & $6|51$ & $0|32$ & $0|31$ & $0|30$ & $0|22$ & $10|44$ \\
& & ProAgent~\cite{10.1609/aaai.v38i16.29710}
& $50|83$ & $50|75$ & $0|58$ & $0|44$ & $0|29$ & $0|24$ & $17|52$ \\
& & Collab-Overcooked~\cite{sun-etal-2025-collab}
& $8|45$ & $0|13$ & $0|9$ & $0|8$ & $0|6$ & $0|5$ & $1|14$ \\
& & CoELA~\cite{zhang2023building}
& $0|53$ & $0|37$ & $0|44$ & $0|21$ & $0|17$ & $0|22$ & $0|32$ \\
\cmidrule(lr){3-10}
& & \textbf{DriCo (Proposed)}
& \cellcolor{LightCyan}$\mathbf{100|100}$
& \cellcolor{LightCyan}$\mathbf{100|100}$
& \cellcolor{LightCyan}$\mathbf{62|90}$
& \cellcolor{LightCyan}$\mathbf{82|86}$
& \cellcolor{LightCyan}$\mathbf{0|32}$
& \cellcolor{LightCyan}$\mathbf{0|39}$
& \cellcolor{LightCyan}$\mathbf{57|75}$ \\
\cmidrule(lr){2-10}

& \multirow{5}{*}{Llama-3.1 8B}
& RoCo~\cite{10610855}
& $26|93$ & $0|54$ & $0|32$ & $0|31$
& \cellcolor{LightCyan}$0|30$
& $0|22$ & $4|44$ \\
& & ProAgent~\cite{10.1609/aaai.v38i16.29710}
& $50|78$ & $33|40$ & $0|32$ & $0|36$ & $0|28$ & $0|21$ & $14|39$ \\
& & Collab-Overcooked~\cite{sun-etal-2025-collab}
& $4|33$ & $0|15$ & $0|12$ & $0|11$ & $0|9$ & $0|7$ & $1|15$ \\
& & CoELA~\cite{zhang2023building}
& $40|75$ & $0|31$ & $0|29$ & $0|21$ & $0|11$ & $0|10$ & $7|30$ \\
\cmidrule(lr){3-10}
& & \textbf{DriCo (Proposed)}
& \cellcolor{LightCyan}$\mathbf{86|91}$
& \cellcolor{LightCyan}$\mathbf{56|72}$
& \cellcolor{LightCyan}$\mathbf{53|71}$
& \cellcolor{LightCyan}$\mathbf{53|64}$
& $0|24$
& \cellcolor{LightCyan}$\mathbf{0|25}$
& \cellcolor{LightCyan}$\mathbf{41|58}$ \\

\midrule

\multirow{10}{*}{\rotatebox[origin=c]{90}{\texttt{Counter Circuit}}}
& \multirow{5}{*}{Qwen-2.5 7B}
& RoCo~\cite{10610855}
& $60|76$ & $12|41$ & $0|34$ & $0|34$ & $0|28$ & $0|22$ & $12|39$ \\
& & ProAgent~\cite{10.1609/aaai.v38i16.29710}
& $40|58$ & $0|28$ & $0|32$ & $4|38$ & $0|23$ & $0|21$ & $7|33$ \\
& & Collab-Overcooked~\cite{sun-etal-2025-collab}
& $36|62$ & $8|41$ & $0|30$ & $0|35$ & $0|28$ & $0|24$ & $7|37$ \\
& & CoELA~\cite{zhang2023building}
& $64|73$ & $36|51$ & $20|49$ & $56|72$
& \cellcolor{LightCyan}$4|45$
& $0|25$ & $30|52$ \\
\cmidrule(lr){3-10}
& & \textbf{DriCo (Proposed)}
& \cellcolor{LightCyan}$\mathbf{76|84}$
& \cellcolor{LightCyan}$\mathbf{100|100}$
& \cellcolor{LightCyan}$\mathbf{52|82}$
& \cellcolor{LightCyan}$\mathbf{68|76}$
& $0|30$
& \cellcolor{LightCyan}$\mathbf{0|29}$
& \cellcolor{LightCyan}$\mathbf{49|67}$ \\
\cmidrule(lr){2-10}

& \multirow{5}{*}{Llama-3.1 8B}
& RoCo~\cite{10610855}
& $16|49$ & $4|37$ & $0|41$ & $0|41$ & $0|27$ & $0|18$ & $3|35$ \\
& & ProAgent~\cite{10.1609/aaai.v38i16.29710}
& $4|39$ & $0|35$ & $0|32$ & $0|26$
& \cellcolor{LightCyan}$0|30$
& $0|19$ & $1|30$ \\
& & Collab-Overcooked~\cite{sun-etal-2025-collab}
& $4|42$ & $4|43$ & $0|33$ & $0|36$ & $0|27$
& \cellcolor{LightCyan}$0|20$
& $1|33$ \\
& & CoELA~\cite{zhang2023building}
& $4|30$ & $4|28$ & $16|44$ & $0|26$ & $0|17$ & $0|17$ & $4|27$ \\
\cmidrule(lr){3-10}
& & \textbf{DriCo (Proposed)}
& \cellcolor{LightCyan}$\mathbf{96|97}$
& \cellcolor{LightCyan}$\mathbf{8|41}$
& \cellcolor{LightCyan}$\mathbf{32|53}$
& \cellcolor{LightCyan}$\mathbf{68|73}$
& $0|26$
& $0|17$
& \cellcolor{LightCyan}$\mathbf{34|51}$ \\

\bottomrule
\end{tabular}
\caption{
Full performance of LLM-Overcooked.
Each entry reports Success Rate (SR) and Progress Completeness (PC) in percent,
shown as SR [\%] | PC [\%].
}
\label{appendix:tab_layout_results_full}
\end{table*}

Across all layouts and backbone models, DriCo achieves the highest average SR and PC (Table~\ref{appendix:tab_layout_results_full}). The improvements are particularly pronounced on L1--L4, where successful completion requires agents to maintain consistent role assignments and execute explicit or counter-mediated handoffs over multiple steps. On L5--L6, complete success remains challenging for all methods; DriCo maintains competitive intermediate progress.

\newpage
\paragraph{Agent Scaling.}
We further evaluate the scalability of DriCo by increasing the number of agents in the \texttt{Cramped Room} layout. 








\begin{table}[h]
\small
\centering
\begin{tabular}{l | c c c c c c | c}
\toprule
\textbf{\# Agents}
& \textbf{L1} & \textbf{L2} & \textbf{L3} & \textbf{L4} & \textbf{L5} & \textbf{L6}
& \textbf{Avg.} \\
\midrule

\textbf{2 Agents}
& $80\,|\,91$
& $93\,|\,95$
& $40\,|\,61$
& $46\,|\,62$
& $7\,|\,36$
& $0\,|\,24$
& $\mathbf{44\,|\,62}$ \\

\midrule

\textbf{3 Agents}
& $80\,|\,80$
& $60\,|\,73$
& $33\,|\,77$
& $13\,|\,47$
& $0\,|\,44$
& $0\,|\,24$
& $\mathbf{31\,|\,58}$ \\

\midrule

\textbf{4 Agents}
& $73\,|\,87$
& $33\,|\,78$
& $93\,|\,98$
& $0\,|\,33$
& $0\,|\,55$
& $0\,|\,44$
& $\mathbf{33\,|\,66}$ \\

\bottomrule
\end{tabular}
\caption{
Performance of DriCo with different numbers of agents on the \texttt{Cramped Room} layout using Qwen-2.5 7B.
Each entry reports Success Rate (SR) and Progress Completeness (PC) in percent, shown as SR [\%] $|$ PC [\%].
}
\label{appendix:tab_agent_scaling}
\end{table}

Table~\ref{appendix:tab_agent_scaling} reports performance across task difficulty levels using Qwen-2.5 7B. This evaluation examines whether DriCo maintains effective coordination as the number of interacting agents and potential coordination dependencies increase.
As the number of agents increases from two to four, DriCo maintains non-trivial task success despite the increased coordination complexity. The average success rates are $44\%$, $31\%$, and $33\%$ for the 2-, 3-, and 4-agent settings, respectively.

\paragraph{Baseline Drift Count Comparison.}
We additionally compare coordination drift across methods using the same evaluator. This analysis examines whether DriCo's reduction in coordination drift extends beyond its own intervention process and corresponds to improved task performance. 

\begin{table}[h]
\centering
\small
\begin{tabular}{lccc|cc}
\toprule
\textbf{Method}
& \textbf{Conflict}
& \textbf{Redundancy}
& \textbf{Loop}
& \textbf{SR [\%]} 
& \textbf{PC [\%]}
\\
\midrule

RoCo~\cite{10610855}
& $\mathbf{2}$ & $22$ & $51$ & $12$ & $41$ \\

ProAgent~\cite{10.1609/aaai.v38i16.29710}
& $7$ & $53$ & $28$ & $0$ & $28$ \\

Collab-Overcooked~\cite{sun-etal-2025-collab}
& $6$ & $12$ & $31$ & $8$ & $41$ \\

CoELA~\cite{zhang2023building}
& $3$ & $6$ & $40$ & $36$ & $51$ \\

\midrule

\textbf{DriCo (Proposed)}
& \cellcolor{LightCyan}$\mathbf{2}$
& \cellcolor{LightCyan}$\mathbf{0}$
& \cellcolor{LightCyan}$\mathbf{0}$
& \cellcolor{LightCyan}$\mathbf{100}$ 
& \cellcolor{LightCyan}$\mathbf{100}$ \\

\bottomrule
\end{tabular}
\caption{
Comparison of coordination drift counts on \texttt{Counter Circuit} L2 using Qwen-2.5 7B. All methods are evaluated using the same drift evaluator.
}
\label{appendix:tab_baseline_drift_counts}
\end{table}

Table~\ref{appendix:tab_baseline_drift_counts} reports the numbers of detected conflicts, redundancies, and loops together with SR and PC on the \texttt{Counter Circuit} L2 task using Qwen-2.5 7B.
DriCo achieves the lowest redundancy and loop counts while attaining the highest task SR. In particular, it eliminates the observed redundancy and loop failures in this setting, whereas the baselines exhibit substantially more unresolved coordination failures. Because SR and PC are independent task-level metrics rather than the drift-derived training signal, the simultaneous improvement in task success and measured coordination drift indicates that DriCo's gains are not limited to reducing its own optimization criterion.




\paragraph{Failure Analysis on L5--L6 Tasks.}
Although DriCo achieves meaningful intermediate progress on L5--L6 tasks, successful completion remains difficult. A representative failure case is shown below.

\begin{tcolorbox}[
  title={Failure Analysis},
  colback=white,
  colframe=black,
  boxrule=0.6pt,
  arc=2pt,
  left=6pt,right=6pt,top=4pt,bottom=4pt,
  fonttitle=\bfseries,
  breakable
]
\small

\textbf{Current state:}
\texttt{boiled\_zucchini\_slices} have been removed from \texttt{pot0} and placed on the counter. The correct next destination is \texttt{blender0}.

\medskip
\textbf{Chef sub-goal:}
\texttt{Pick up boiled\_zucchini\_slices from counter and put them into pot0.}

\textbf{Assistant sub-goal:}
\texttt{Pick up boiled\_zucchini\_slices from counter and put them into blender0.}

\medskip
\textbf{Observed outcome:}
The Chef obtains the ingredient first, returns it to \texttt{pot0}, and executes \texttt{cook(pot0)}.
The Assistant subsequently attempts \texttt{pickup(boiled\_zucchini\_slices, counter)}, although the ingredient is no longer present.

\medskip
\textbf{Recovery:}
After detecting the resulting coordination drift, \texttt{Coordinator} updates the shared context and revises the affected sub-goals toward a feasible continuation of the recipe.

\medskip
\textbf{Failure:}
The episode therefore reaches the fixed timestep limit before the long-horizon recipe can be completed.
\end{tcolorbox}

DriCo detects the resulting drift, revises the shared context, and redirects the affected agents toward a feasible continuation of the task. Without this intervention, the outdated sub-goals would likely persist, whereas DriCo restores a feasible execution path. 
However, because several timesteps have already been consumed by the invalid transition before recovery, the remaining episode horizon may be insufficient for completing the long sequence of dependent operations required by L5--L6 recipes, including ingredient preparation, composition, baking, plating, and delivery. This case indicates that the residual difficulty on L5--L6 arises from the combination of long task dependencies and the limited remaining horizon after an intermediate coordination error.

\appsubsection{Case Studies}
\label{appendix:coordinator_invalid_subgoal}

\paragraph{\texttt{Coordinator} Rejection of Redundant Sub-Goals.}
We provide an example showing how \texttt{Coordinator} intervention prevents redundancy.

\begin{tcolorbox}[
  title={Coordinator Intervention Example: Rejecting Redundancy and Refining the Sub-Goal},
  colback=orange!5,
  colframe=gray,
  coltitle=white,
  fonttitle=\bfseries,
  boxrule=0.6pt,
  arc=2pt,
  left=6pt,right=6pt,top=4pt,bottom=4pt
]
\textbf{Initial Assistant sub-goal:}

\begin{quote}
Pick up sweet\_potato\_slices from chopping\_board0 and place them on the counter.
\end{quote}

\textbf{Coordinator critique:}

\begin{quote}
\textbf{Drift:} redundancy

\textbf{Feedback:} Assistant is working on the same sub-goal as Chef. Assistant should wait for Chef to place the next required item on the counter.
\end{quote}

\textbf{Decision:} \texttt{Reject}

\medskip
\hrule
\medskip

\textbf{Refined Assistant sub-goal:}

\begin{quote}
Wait for Chef to place the next required item on the counter.
\end{quote}

\textbf{Coordinator critique:}

\begin{quote}
\textbf{Appropriate sub-goal.}

\textbf{Explanation:} Assistant's sub-goal is appropriate because Assistant is waiting for Chef to place the next required item on the counter.
\end{quote}

\textbf{Decision:} \texttt{Pass}

\textbf{Actor output:}

\begin{quote}
\texttt{action: wait(1)}
\end{quote}

\textbf{Interpretation.}
The first sub-goal is rejected because it duplicates \texttt{Chef}'s current sweet-potato transfer. 
After incorporating the feedback, \texttt{Assistant} switches to a dependency-aware waiting sub-goal. 
This is accepted because waiting for \texttt{Chef}'s counter handoff is necessary for coordinated progress and is not considered a loop.
\end{tcolorbox}

\paragraph{\texttt{Actor} \texttt{<done>} Triggered Replanning.}
\label{appendix:done_replanning}

As described in Section~\ref{sec:4.2_hierarchical_architecture}, \texttt{Actor} produces not only primitive actions but also a termination signal, denoted by the \texttt{<done>} tag.
When \texttt{<done>} is emitted, the signal is passed to \texttt{Planner} and \texttt{Coordinator}, which then trigger sub-goal replanning using the latest buffered observations and shared context.
This mechanism allows the system to terminate sub-goals that are already resolved, indirectly executable through another agent, or invalid under the current environment state.

We provide two representative examples below.

\begin{tcolorbox}[
  title={Case 1: \texttt{<done>} after a Handoff-Oriented Sub-Goal},
  colback=green!5,
  colframe=gray,
  boxrule=0.6pt,
  arc=2pt,
  left=6pt,right=6pt,top=4pt,bottom=4pt
]
\small
\textbf{Sub-goal.}
\texttt{``Pass the item in pot to Assistant''}

\vspace{2pt}
\textbf{Actor output (Chef).}
\begin{quote}
\texttt{action: pass\_item\_to(assistant, sweet\_potato\_slices)} \\
\texttt{done: true}
\end{quote}

\textbf{Observed behavior.}
After emitting \texttt{done=true}, Chef loads a fallback queue \texttt{[wait(1)]}, while Assistant proceeds with
\texttt{pickup(sweet\_potato\_slices, pot)}.

\textbf{Interpretation.}
This case shows that \texttt{Actor} can terminate its own sub-goal once the handoff intent has been established, instead of forcing unnecessary low-level execution.
The \texttt{<done>} signal allows the control flow to move back to \texttt{Planner} and \texttt{Coordinator}, while the partner agent continues the relevant execution under the updated shared context.
\end{tcolorbox}

\vspace{4pt}

\begin{tcolorbox}[
  title={Case 2: \texttt{<done>} for an Invalid Sub-Goal},
  colback=green!5,
  colframe=gray,
  boxrule=0.6pt,
  arc=2pt,
  left=6pt,right=6pt,top=4pt,bottom=4pt
]
\small
\textbf{Sub-goal.}
\texttt{``Eat the sweet\_potato\_slices''}

\vspace{2pt}
\textbf{Actor output (Chef).}
\begin{quote}
\texttt{action: eat(sweet\_potato\_slices)} \\
\texttt{done: true}
\end{quote}

\textbf{Observed behavior.}
The proposed action is not part of the valid cooking interface.
After emitting \texttt{done=true}, Chef again falls back to \texttt{[wait(1)]}, after which the system transitions to the next sub-goal generation step.

\textbf{Interpretation.}
This example illustrates how \texttt{Actor} handles an invalid or task-inappropriate sub-goal.
Instead of repeatedly executing an infeasible action, \texttt{Actor} emits \texttt{<done>}, which triggers replanning.
\texttt{Coordinator} then updates the shared context, and \texttt{Planner} generates a new sub-goal conditioned on the revised team state.
This prevents the team from remaining stuck on an invalid execution path.
\end{tcolorbox}

These examples show that the \texttt{<done>} signal is not merely a sub-goal completion marker.
It also functions as a control mechanism for hierarchical recovery: when the current sub-goal is already resolved, indirectly delegated, or invalid, \texttt{Actor} can terminate execution early and hand control back to \texttt{Planner} and \texttt{Coordinator} for replanning.

\appsection{Declaration of LLM Usage}\label{appendix:llm}
This work uses LLMs as core components of the proposed
multi-agent coordination framework. Specifically, \texttt{Coordinator}, \texttt{Planner}, and \texttt{Actor} modules are instantiated with instruction-tuned LLM backbones, including
Qwen-2.5 7B~\cite{qwen25} and Llama-3.1 8B~\cite{meta_llama3}. 
The LLMs are adapted using LoRA~\cite{hu2022lora}-based fine-tuning with module-specific adapters.
\texttt{Coordinator} is optimized with a preference-based objective using
coordination drift as preference signals, \texttt{Planner} is trained
with SFT on reference sub-goals, and \texttt{Actor} is trained
with a sub-goal-conditioned preference-based actor--critic objective. Thus, LLMs are an essential part of the proposed method, training pipeline, and experimental evaluation.

\appsection{Limitations, Future Directions, and Broader Impact}\label{appendix:future}
The proposed DriCo framework aims to improve the reliability of LLM-based multi-agent systems by addressing \emph{coordination drift} in long-horizon collaborative tasks. By explicitly modeling conflicts, redundant sub-goals, and looping behaviors, DriCo provides a mechanism for detecting and mitigating coordination failures that can accumulate over time. These capabilities may benefit applications that require persistent team-level alignment, such as collaborative robotics, interactive planning, assistive agents, logistics, and human-agent teaming.
Beyond the setting studied in this work, the broader development of reliable multi-agent systems raises several important research directions.

\paragraph{Decentralized and Peer-to-Peer Coordination.}
As multi-agent systems grow in scale and diversity, maintaining a consistent team-level understanding without excessive communication becomes increasingly important. Centralized, decentralized, and hybrid coordination structures offer different trade-offs among information aggregation, communication efficiency, robustness, and decision consistency. A broader research direction is to develop peer-to-peer mechanisms in which agents collectively maintain shared context through local message passing, consensus protocols, or gossip-style updates. 
Game-theoretic reasoning may further support local resolution of coordination conflicts through negotiation, bargaining, and adaptive role allocation.

\paragraph{Adaptive Communication and Intervention.}
Determining when agents should communicate, revise plans, or continue independent execution remains a fundamental challenge in long-horizon coordination. Frequent communication may improve shared understanding but incur substantial inference and replanning costs, whereas sparse communication may allow coordination failures to propagate.
An important direction is therefore to estimate the value of coordination by comparing the expected improvement in team performance against the cost of communication and intervention. 
Such mechanisms could support adaptive information exchange, deferring updates in stable states while prioritizing coordination when the anticipated benefit is substantial.

\paragraph{Toward Physical Multi-Agent Intelligence.}
A promising direction is to extend drift-aware coordination to physical AI systems, where multiple embodied agents must coordinate perception, planning, communication, and physical execution. 
In multi-robot collaboration, the general drift-verification interface could incorporate spatial conflicts, resource contention, physical feasibility, safety constraints, and execution progress while preserving shared-context construction and targeted intervention. 
This extension could support coordinated manipulation, collaborative navigation, logistics, search and rescue, and human--robot teaming.

\paragraph{Long-Term Safety and Human--Agent Collaboration.}
Reliable deployment of LLM-based multi-agent systems in human-centric environments requires coordination processes that remain interpretable, controllable, and aligned with human intent. 
Human-in-the-loop coordination may allow operators to inspect shared context, provide feedback, revise team objectives, or override unsafe responsibility allocation and interventions. More broadly, robust coordination should account for heterogeneous, unreliable, or adversarial participants that may introduce inconsistent information or destabilize team behavior.
Developing mechanisms for trust estimation, anomaly detection, accountability, and safe recovery remains essential for multi-agent systems operating in safety-sensitive environments.


\end{document}